\documentclass[12pt]{article}
\usepackage{geometry}

\usepackage{svg}
\usepackage{amsmath, amssymb, graphicx,color,mathtools,amsthm,xcolor}
\usepackage{caption, subcaption}
\usepackage{cite}
\usepackage{subcaption}
\usepackage{array}
\usepackage{url}
\usepackage{tikz}
\usepackage{tabularx}
\usepackage{microtype}
\usepackage{hyperref,color}

\usepackage{cite}
\usepackage{xurl}
\usepackage{amssymb,amsmath}
\usepackage{bm}
\usepackage{graphicx}
\usepackage{enumerate}
\usepackage{microtype}
\usepackage{color}
\usepackage{hyperref}
\usepackage{multirow}
\usepackage{svg}
\usepackage{array}
\usepackage{float}
\usepackage{listings}

\usepackage{booktabs}
\usepackage[dvipsnames]{xcolor}
\graphicspath{{./Figures/}}

\usepackage{xcolor}
\usepackage{caption}
\usepackage{subcaption}

\usepackage{algorithm}
\usepackage{algpseudocode}
\usepackage{amsmath}
\usepackage{amssymb}
\newcolumntype{C}[1]{>{\centering\let\newline\\\arraybackslash\hspace{0pt}}m{#1}}

\definecolor{webgreen}{rgb}{0,.35,0}
\definecolor{webbrown}{rgb}{.6,0,0}
\definecolor{RoyalBlue}{rgb}{0,0,0.9}
\definecolor{purp}{rgb}{0.6,0.05,0.8}
\definecolor{ora}{rgb}{0.7,0.35,0.02}

\newtheorem{theorem}{Theorem}[section]
\newtheorem{lemma}[theorem]{Lemma}
\newtheorem{proposition}[theorem]{Proposition}
\newtheorem{corollary}[theorem]{Corollary}
\newtheorem{assumption}[theorem]{Assumption}
\newtheorem{remark}[theorem]{Remark}

\hypersetup{
   colorlinks=true, linktocpage=true, 
   urlcolor=webbrown, linkcolor=RoyalBlue, citecolor=webgreen,
   pdfauthor={Zixi Yi, Gary P. T. Choi},
   pdfsubject={Conditioning-Aware Surface Parameterization for Finite Spectral Geometry}
}

\title{Conditioning-Aware Surface Parameterization for Finite Spectral Geometry}
\author{Zixi Yi$^{1}$, Gary P. T. Choi$^{2,\ast}$\\
\\
\footnotesize{$^{1}$School of Mathematics and Statistics, Central South University}\\
\footnotesize{$^{1}$Department of Mathematics, The Chinese University of Hong Kong}\\
\footnotesize{$^\ast$To whom correspondence should be addressed; E-mail: ptchoi@cuhk.edu.hk}
}
\date{ }

\begin{document}

\maketitle

\begin{abstract}
Surface parameterization is a fundamental task in geometry processing and shape analysis. For genus-0 closed surfaces, spherical parameterizations are commonly assessed using angle and area distortion, but subsequent shape analysis often differentiates finite spectral reconstructions. In this work, we study how the parameterization affects the conditioning of these differential computations. For finite spherical-harmonic reconstructions of genus-0 closed surfaces, we formulate a differential transfer operator that maps input normal perturbations to changes in mean curvature, Gaussian curvature, and the Laplace--Beltrami coordinate vector. We first show that finite spectral projection is equivariant under rotations but not under general reparameterizations. We then prove that scalar angle and area distortion measures do not, in general, determine the local second-order differential response. Our stability analysis separates the effects of sampling, finite-band differentiation, and geometric sensitivity, while an operator factorization further identifies estimator sensitivity, deformation scale, and directional coupling. We also derive a finite-probe bound that relates empirical differential risk to restricted worst-case amplification through probe-frame conditioning and deformation-space coverage. Based on these results, we propose fidelity-constrained spectral-degree selection followed by fixed-degree tangential refinement of the spherical parameterization. Experiments on 39 test surfaces and three baseline mapping families show a reduction in the combined normalized differential-response risk in 114 of 117 configurations under independent perturbations. Altogether, our work provides a representation-aware way to select and refine surface parameterizations according to the stability of downstream differential computations. 
\end{abstract}

\section{Introduction}
\label{sec:introduction}
Surface parameterization provides a common domain for representing, registering, differentiating, and analyzing surfaces~\cite{FloaterHormann2005}. In particular, parameterization quality is conventionally assessed primarily through geometric properties of the map itself, including angular, area, and metric distortion. For genus-0 closed surfaces, various methods have been developed over the past few decades for achieving spherical conformal parameterization~\cite{haker2000conformal,GuWangChanThompsonYau2004,crane2013robust,ChoiLamLui2015,choi2020parallelizable,LiaoHuangLinYueh2024,TanLiLinYau2025}, spherical area-preserving parameterization~\cite{CuiEtAl2019,LyuLuiChoi2024,HuangLiaoLin2024,sutti2024riemannian,LiuYuehSAEM2026}, or spherical parameterization minimizing other distortion measures~\cite{NadeemEtAl2017,hu2017advanced,wang2018novel}. These methods primarily control map-level properties, including conformality, area distortion, and injectivity.

The spherical parameterization also affects the accuracy of finite surface representations. Stretch-minimizing spherical parameterizations were developed in part to reduce undersampling in subsequent surface representations~\cite{PraunHoppe2003}, while low-distortion spherical maps have been shown to improve the accuracy of spherical-harmonic shape representations~\cite{BrechbuhlerGerigKubler1995,QiuWangLiuMio2009}. Related approaches have jointly adapted the parameter domain and harmonic representation for shape description~\cite{shaqfa2021spherical,ChoiGiriKumar2022,choi2025hemispheroidal}. These studies connect parameterization quality to representation fidelity, but they do not characterize the sensitivity of differential quantities computed from the truncated representation.

Reparameterization-invariant representations and distances treat a continuous surface independently of its coordinates~\cite{KurtekEtAl2011,GutmanEtAl2015}. Finite spectral truncation changes this setting: a general reparameterization changes the functions presented to the projector and can therefore change the reconstructed surface. Differentiation makes this distinction more consequential. The accuracy and stability of discrete curvature and Laplace--Beltrami quantities depend on the sampling and local geometry of the reconstructed triangulation~\cite{MeyerEtAl2003,Xu2004,Rusinkiewicz2004,HildebrandtPolthierWardetzky2006,WardetzkyEtAl2007}. Thus parameterization-dependent sampling enters before spectral truncation, while differentiation is applied after the finite representation has been formed.

\begin{figure}[t]
    \centering
    \includegraphics[width=1\textwidth]{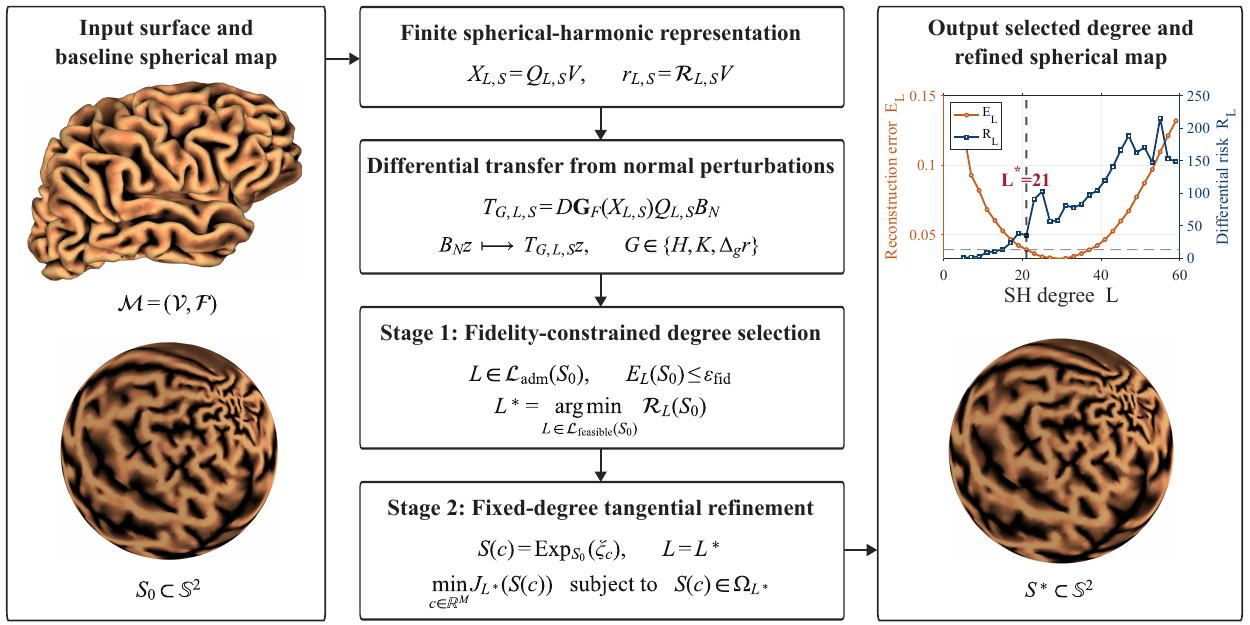}
    \caption{\textbf{Overview of the conditioning-aware framework for degree selection and parameterization refinement.}
    The two-stage design separates spectral-complexity selection from subsequent geometric refinement of the spherical parameterization.}
    \label{fig:conditioning_framework}
\end{figure}

These observations motivate treating parameterization quality as a property of the finite representation and the downstream operator together. In this work, we study this viewpoint for finite spherical-harmonic representations of genus-zero closed surfaces, using mean curvature $H$, Gaussian curvature $K$, and the Laplace--Beltrami coordinate vector $\Delta_g r$ as representative differential responses. Specifically, we propose a conditioning-aware framework (see Figure~\ref{fig:conditioning_framework}) that starts from an input surface and a baseline spherical parameterization, constructs a finite spherical-harmonic representation and its associated differential transfer operator, and performs fidelity-constrained spectral-degree selection followed by fixed-degree tangential refinement. The main contributions of our work are as follows:
\begin{itemize}
    \item We formulate differential conditioning as a finite-representation design problem by introducing a transfer-operator-based risk for the mean curvature, Gaussian curvature, and Laplace--Beltrami coordinate responses.

    \item We develop a two-stage parameterization procedure consisting of fidelity-constrained spectral-degree selection followed by fixed-degree conditioning-aware tangential refinement.

   \item We derive stability and finite-probe certification bounds that identify how sampling, finite-band differentiation, estimator sensitivity, deformation scale, and directional coupling affect differential risk.
\end{itemize}

The remainder of the paper is organized as follows. Section~\ref{sec:formulation} introduces the finite spherical-harmonic representation and the differential transfer operator. Section~\ref{sec:parameterization_dependence} studies the dependence of finite spectral geometry on the spherical parameterization and establishes the local second-order non-reducibility result. Section~\ref{sec:differential_stability} develops the continuum and finite-band stability estimates, including the operator factorization and the extension to compact reference manifolds. Section~\ref{sec:optimization} presents the differential-risk functional, the fidelity-constrained degree-selection procedure, and the fixed-degree parameterization refinement method. Section~\ref{sec:numerical_experiments} describes the numerical setup and verifies the sampling, differential, and finite-difference estimates. Section~\ref{sec:conditioning_results} reports the conditioning-aware parameterization results. Section~\ref{sec:discussion} discusses the interpretation and limitations of the results, and Section~\ref{sec:conclusion} concludes the paper.

\section{Finite Spectral Representation and Differential Transfer}
\label{sec:formulation}

\subsection{Centered spherical-harmonic reconstruction}
\label{sec:sh_reconstruction}

Let $\mathcal M=(\mathcal V,\mathcal F)$ be a genus-zero closed triangular mesh with vertex-coordinate matrix $V\in\mathbb R^{n\times3}$ and the set of triangular faces $\mathcal{F}$, and let $S=(s_1,\ldots,s_n)\subset\mathbb S^2$ be a spherical parameterization of $\mathcal{M}$. For degree $L$, let $\mathcal H_L=\bigoplus_{\ell=0}^{L}\mathcal H_\ell$, and let $Y_{L,S}\in\mathbb R^{n\times(L+1)^2}$ be the sampling matrix of a real $L^2(\mathbb S^2)$-orthonormal spherical-harmonic basis.

Let $W_S=\operatorname{diag}(\omega_1,\ldots,\omega_n)$, where $\omega_i>0$ and $\sum_i\omega_i=4\pi$. For nodal data $X$, define the weighted centroid $\bar X_S=(\mathbf 1^TW_SX)/(\mathbf 1^TW_S\mathbf 1)$ and constant projection $P_{0,S}X=\mathbf 1\bar X_S$.

The centered degree-$L$ hyperinterpolant is
\begin{equation}
\label{eq:continuous_reconstruction}
\mathcal R_{L,S}X
=
\mathbf 1_{\mathbb S^2}\bar X_S
+
\mathcal Y_L
Y_{L,S}^{T}W_S
(I-P_{0,S})X,
\end{equation}
where $\mathcal Y_L$ denotes spherical-harmonic synthesis. Sampling $\mathcal R_{L,S}X$ at $S$ gives $Q_{L,S}X$, where
\begin{equation}
\label{eq:discrete_reconstruction_operator}
Q_{L,S}
=
P_{0,S}
+
Y_{L,S}Y_{L,S}^{T}W_S(I-P_{0,S}).
\end{equation}

We also define $b_{L,S}$ by
\begin{equation}
\label{eq:sampling_constant}
b_{L,S}
=
\lambda_{\max}
\left(
Y_{L,S}^{T}W_SY_{L,S}
\right).
\end{equation}
Equip nodal data with the weighted norm $\|X\|_{W_S}^2=\operatorname{tr}(X^TW_SX)$. We have the following result:

\begin{lemma}[Hyperinterpolation stability]
\label{lem:hyperinterpolation_stability}
For every $X\in\mathbb R^{n\times3}$,
\begin{equation}
\label{eq:reconstruction_l2_stability}
\|\mathcal R_{L,S}X\|_{L^2(\mathbb S^2)}
\leq
\bigl(1+\sqrt{b_{L,S}}\bigr)
\|X\|_{W_S}.
\end{equation}
\end{lemma}

\begin{proof}
Since $\mathcal Y_L$ is an isometry on spherical-harmonic coefficients, we have
\begin{equation}
\left\|
\mathcal Y_L
Y_{L,S}^{T}W_S(I-P_{0,S})X
\right\|_{L^2}
\leq
\sqrt{b_{L,S}}\,
\|(I-P_{0,S})X\|_{W_S}.
\end{equation}
The operator $I-P_{0,S}$ is $W_S$-orthogonal, while
\begin{equation}
\|\mathbf 1_{\mathbb S^2}\bar X_S\|_{L^2}
\leq
\|X\|_{W_S}.
\end{equation}
The result follows from the triangle inequality.
\end{proof}

For the input surface, write $r_{L,S}:=\mathcal R_{L,S}V$ and $X_{L,S}:=Q_{L,S}V$. Thus $r_{L,S}$ is the continuous finite-band representation and $X_{L,S}$ is its nodal realization.

\subsection{Differential transfer operator}
\label{sec:differential_operator}

Let $N_i$ be the unit normal of the input mesh at vertex $i$ and define the normal displacement operator $B_N z = (z_1 N_1,\ldots,z_n N_n)^T$, where $z\in\mathbb R^n$. The spherical nodes and reference normals are fixed during each directional perturbation.

For $G\in\{H,K,\Delta_g r\}$, let $\mathbf G_F: \mathcal U_F \subset \mathbb R^{n\times3} \longrightarrow \mathbb R^{n\times d_G}$ denote the corresponding nodal geometric response on the fixed face set $\mathcal F$, where $d_G$ is the response dimension: $d_H=d_K=1$ for the scalar curvature responses and $d_{\Delta_g r}=3$ for the vector-valued Laplace--Beltrami coordinate response. Whenever $\mathbf G_F$ is Fr\'echet differentiable at $X_{L,S}$, define
\begin{equation}
\label{eq:differential_transfer_operator}
T_{G,L,S}
=
D\mathbf G_F(X_{L,S})Q_{L,S}B_N.
\end{equation}
Then, for $z\in\mathbb R^n$,
\begin{equation}
\label{eq:differential_expansion}
\mathbf G_F
\left(
Q_{L,S}(V+\varepsilon B_Nz)
\right)
=
\mathbf G_F(X_{L,S})
+
\varepsilon T_{G,L,S}z
+
o(\varepsilon).
\end{equation}
Thus, $T_{G,L,S}$ is the first-order transfer from input normal perturbations to the selected differential response.

\section{Parameterization Dependence of Finite Spectral Geometry}
\label{sec:parameterization_dependence}

\subsection{Non-equivariance of finite SH truncation}
\label{sec:non_equivariance}

Let $P_L:L^2(\mathbb S^2)\to\mathcal H_L$ be the orthogonal projector onto spherical harmonics of degree at most $L$, and define $T_\psi f=f\circ\psi$ for a smooth diffeomorphism $\psi:\mathbb S^2\to\mathbb S^2$.

\begin{proposition}
\label{prop:non_equivariance}
For every $L\geq1$, the projector $P_L$ is $SO(3)$-equivariant but is not equivariant under arbitrary smooth diffeomorphisms of $\mathbb S^2$.
\end{proposition}

\begin{proof}
Each harmonic subspace $\mathcal H_\ell$ is invariant under rotations, and therefore $P_LT_R=T_RP_L$, where $R\in SO(3)$.

For the flow $\psi_t$ generated by a smooth tangent field $\xi$, the conjugated projector $A_L(t)=T_{\psi_t}^{-1}P_LT_{\psi_t}$ satisfies $A_L'(0)=[P_L,\mathcal L_\xi]$.

Take $f=Y_{L0}$ and $\xi=\sin\theta\,e_\theta$. The Legendre recurrence identities yield
\begin{equation}
\mathcal L_\xi Y_{L0} = - \frac{L(L+1)}{\sqrt{(2L+1)(2L-1)}} Y_{L-1,0} + \frac{L(L+1)}{\sqrt{(2L+1)(2L+3)}} Y_{L+1,0}.
\end{equation}
Hence
\begin{equation}
[P_L,\mathcal L_\xi]Y_{L0}
= - \frac{L(L+1)}{\sqrt{(2L+1)(2L+3)}} Y_{L+1,0} \neq 0.
\end{equation}
\end{proof}

Finite-degree SH reconstruction therefore depends on the spherical parameterization beyond the rotational freedom of the sphere.

\subsection{Second-order geometric mechanism and non-reducibility}
\label{sec:non_reducibility}

Consider a smooth immersion $r:\mathbb S^2\to\mathbb R^3$ with induced metric $g$, unit normal $N$, and shape operator $A$. We use the convention $A=dN$, $H=\operatorname{tr}A$, and $\Delta_g r=-HN$. Let $u=fN+\tau$ be a smooth deformation with normal component $f$ and tangential component $\tau$.

Using the standard first-variation formulas for curvature-dependent surface quantities~\cite{DoganNochetto2012}, the variations of mean curvature, Gaussian curvature, and the unit normal are
\begin{align}
\dot H[u]
&=
-\Delta_g f
-
|A|^2 f
+
\nabla_g H\cdot\tau,
\label{eq:variation_H}
\\
\dot K[u]
&=
-\operatorname{cof}(A):\nabla_g^2 f
-
HKf
+
\nabla_g K\cdot\tau,
\label{eq:variation_K}
\\
\dot N[u]
&=
-\nabla_g f
+
A\tau.
\label{eq:variation_N}
\end{align}
Since $\Delta_g r=-HN$, it follows that
\begin{equation}
\label{eq:variation_Delta_r}
D(\Delta_g r)[u]
=
-\dot H[u]N
-
H\dot N[u].
\end{equation}
Thus, the response depends on metric anisotropy and on the relative orientation of the metric, perturbation Hessian, and principal-curvature directions.

At the point under consideration, matrix representations are taken in an orthonormal frame for the round reference metric. All eigenvalues and relative orientations below are measured with respect to this fixed reference metric.

\begin{proposition}
\label{prop:non_reducibility}
Let $x_0$ be a critical point of a smooth scalar function $f$, and suppose
that $g^{-1}(x_0)$ and $D^2f(x_0)$ both have distinct eigenvalues.
Then $\Delta_gf(x_0)$ is not determined by the eigenvalues of
$g^{-1}(x_0)$ alone.
\end{proposition}

\begin{proof}
Write $g^{-1}(x_0)=Q\operatorname{diag}(\lambda_1,\lambda_2)Q^T$ and $D^2f(x_0)=U\operatorname{diag}(h_1,h_2)U^T$. Since $\nabla f(x_0)=0$, $\Delta_gf(x_0)=\operatorname{tr}(g^{-1}(x_0)D^2f(x_0))$.
If $U^TQ=R_\theta$, then
\begin{equation}
\label{eq:frame_dependence}
\Delta_gf(x_0)
=
\frac{(\lambda_1+\lambda_2)(h_1+h_2)}{2}
+
\frac{(\lambda_1-\lambda_2)(h_1-h_2)}{2}
\cos(2\theta).
\end{equation}
Since
$\lambda_1\neq\lambda_2$
and
$h_1\neq h_2$,
the value depends on $\theta$.
\end{proof}

\begin{corollary}
\label{cor:scalar_distortion}
Scalar area and angle distortion measures that depend only on the singular values of the parameterization do not, in general, determine the local continuum second-order response described above.
\end{corollary}

For a purely normal deformation $u=fN$ satisfying
$f(x_0)=0$ and $\nabla f(x_0)=0$,
the curvature variations reduce to
\begin{equation}
\dot H[fN](x_0)=-\Delta_g f(x_0),
\qquad
\dot K[fN](x_0)
=
-\operatorname{cof}(A(x_0)):\nabla_g^2 f(x_0).
\end{equation}
Thus, both responses retain the directional dependence of the perturbation Hessian relative to the local geometric frame.

\section{Differential Stability}
\label{sec:differential_stability}

For fixed $L$, let $\Omega_L$ denote the admissible family of spherical parameterizations satisfying orientation preservation, nondegeneracy of spherical triangles, and the prescribed distortion constraints.

\subsection{Sampling and geometric regularity}
\label{sec:assumptions}

\begin{assumption}[Sampling stability]
\label{ass:sampling_stability}
For fixed $L$,
\begin{equation}
\label{eq:uniform_sampling_bound}
b_L
:=
\sup_{S\in\Omega_L}
b_{L,S}
<
\infty.
\end{equation}
\end{assumption}

\begin{assumption}[Geometric regularity]
\label{ass:geometric_regularization}
For fixed $L$, $\Omega_L$ is compact, every continuous finite-band reconstruction $r_{L,S}$, $S\in\Omega_L$, is an immersion, and $\mathcal K_L=\{X_{L,S}:S\in\Omega_L\}\Subset\mathcal U_F$. Moreover, for each $G\in\{H,K,\Delta_g r\}$, the discrete response $\mathbf G_F$ is $C^1$ on a neighborhood of $\mathcal K_L$.
\end{assumption}

For $S\in\Omega_L$, let $g_{L,S}=(Dr_{L,S})^TDr_{L,S}$ and let $\sigma_1\geq\sigma_2>0$ be the singular values of $Dr_{L,S}$. Define $a_{L,S}$, $\kappa^{\mathrm{2nd}}_{L,S}$, $M_{g,L,S}$, and $M_{A,L,S}$ by
\begin{align}
a_{L,S}
&=
\operatorname*{ess\,inf}_{\mathbb S^2}
\sigma_1\sigma_2,
\label{eq:area_lower_bound}
\\
\kappa^{\mathrm{2nd}}_{L,S}
&=
\operatorname*{ess\,sup}_{\mathbb S^2}
\left(
\frac{\sigma_1}{\sigma_2}
\right)^2,
\label{eq:second_order_anisotropy}
\\
M_{g,L,S}
&=
\|\nabla g_{L,S}\|_{L^\infty},
\label{eq:metric_variation}
\\
M_{A,L,S}
&=
\|A_{L,S}\|_{W^{1,\infty}},
\label{eq:shape_operator_regularization}
\end{align}
where $A_{L,S}$ is the shape operator of $r_{L,S}$.

Set
\begin{equation}
\label{eq:inverse_metric_proxy}
m_{L,S}
=
\frac{
\sqrt{\kappa^{\mathrm{2nd}}_{L,S}}
}{
a_{L,S}
}.
\end{equation}
Since
\[
\|g_{L,S}^{-1}\|_2
=
\frac{1}{\sigma_2^2}
=
\frac{\sigma_1/\sigma_2}{\sigma_1\sigma_2},
\]
we have
\begin{equation}
\label{eq:inverse_metric_bound}
\|g_{L,S}^{-1}\|_2
\leq
m_{L,S}.
\end{equation}
Moreover,
\[
\partial_k g^{-1}
=
-g^{-1}(\partial_kg)g^{-1},
\]
so that
\begin{equation}
\label{eq:inverse_metric_derivative_bound}
\|\nabla g_{L,S}^{-1}\|_{L^\infty}
\lesssim
m_{L,S}^2M_{g,L,S}.
\end{equation}

Define
\begin{align}
\Phi_{H,L,S}
&=
m_{L,S}
+
m_{L,S}^2M_{g,L,S}
+
M_{A,L,S}^2
+
M_{A,L,S},
\label{eq:phi_H}
\\
\Phi_{K,L,S}
&=
M_{A,L,S}
\left(
m_{L,S}
+
m_{L,S}^2M_{g,L,S}
\right)
+
M_{A,L,S}^3
+
M_{A,L,S}^2,
\label{eq:phi_K}
\\
\Phi_{\Delta,L,S}
&=
\Phi_{H,L,S}
+
M_{A,L,S}
\left(
m_{L,S}^{1/2}
+
M_{A,L,S}
\right).
\label{eq:phi_Delta}
\end{align}

All reference-domain Sobolev norms are taken with respect to the round metric. On the stated compact regular family, the normal field and the required metric-comparison constants are uniformly bounded, so the decomposition $u=fN+\tau$ defines bounded maps between the Sobolev spaces used below.
\begin{proposition}[Geometric control of the continuum linearization]
\label{prop:continuum_geometric_control}
Let $r_{L,S}$ satisfy Assumption~\ref{ass:geometric_regularization}. For every smooth deformation $u=fN+\tau$, the continuum linearizations satisfy
\begin{align}
\|\dot H[u]\|_{L^2}
&\lesssim
\Phi_{H,L,S}
\|u\|_{H^2},
\label{eq:continuum_H_bound}
\\
\|\dot K[u]\|_{L^2}
&\lesssim
\Phi_{K,L,S}
\|u\|_{H^2},
\label{eq:continuum_K_bound}
\\
\|D(\Delta_g r)[u]\|_{L^2}
&\lesssim
\Phi_{\Delta,L,S}
\|u\|_{H^2}.
\label{eq:continuum_Delta_bound}
\end{align}
The implicit constants are uniform on compact uniformly nondegenerate subfamilies of $\Omega_L$.
\end{proposition}

\begin{proof}
The local expression for the Laplace--Beltrami operator involves $g^{-1}$ and its first derivatives. By \eqref{eq:inverse_metric_bound} and \eqref{eq:inverse_metric_derivative_bound},
\begin{equation}
\label{eq:laplace_f_bound}
\|\Delta_g f\|_{L^2}
\lesssim
\left(
m_{L,S}
+
m_{L,S}^2 M_{g,L,S}
\right)
\|f\|_{H^2}.
\end{equation}

Using \eqref{eq:variation_H}, \eqref{eq:laplace_f_bound}, and the bounds $\|A\|_{L^\infty}\lesssim M_{A,L,S}$ and $\|\nabla_gH\|_{L^\infty}\lesssim M_{A,L,S}$ gives \eqref{eq:continuum_H_bound} with the definition \eqref{eq:phi_H}.

Similarly, \eqref{eq:variation_K}, metric control of the covariant Hessian, and $\|\operatorname{cof}(A)\|_{L^\infty}\lesssim M_{A,L,S}$, $\|HK\|_{L^\infty}\lesssim M_{A,L,S}^3$, and $\|\nabla_gK\|_{L^\infty}\lesssim M_{A,L,S}^2$ give \eqref{eq:continuum_K_bound} with \eqref{eq:phi_K}.

Finally, combining \eqref{eq:variation_N} and \eqref{eq:variation_Delta_r} with $\|H\|_{L^\infty}\lesssim M_{A,L,S}$ and $\|\nabla_gf\|_{L^2}\lesssim m_{L,S}^{1/2}\|f\|_{H^2}$ gives \eqref{eq:continuum_Delta_bound} with \eqref{eq:phi_Delta}.
\end{proof}

The continuum estimate identifies geometric sources of sensitivity. For the discrete estimators, the corresponding finite-band factor is defined directly below.

For the discrete geometric operators, define
\begin{equation}
\label{eq:geometric_linearization_bound}
C_{G,L,S}
=
\sup_{0\neq v\in\mathcal H_L^3}
\frac{
\|D\mathbf G_F(X_{L,S})[\mathcal S_Sv]\|_{2,n}
}{
\|v\|_{H^2(\mathbb S^2)}
}.
\end{equation}
Assumption~\ref{ass:geometric_regularization} implies
\begin{equation}
\label{eq:uniform_geometric_constant}
C_{G,L}
:=
\sup_{S\in\Omega_L}
C_{G,L,S}
<
\infty.
\end{equation}

\subsection{Operator interpretation of the geometric factor}
\label{sec:operator_factorization}

Let $J_{G,L,S}$ denote the matrix representation of $D\mathbf G_F(X_{L,S})$ under column-wise vectorization:
\begin{equation}
\operatorname{vec}
\left(
D\mathbf G_F(X_{L,S})[U]
\right)
=
J_{G,L,S}\operatorname{vec}(U).
\end{equation}

Index the real spherical-harmonic basis by $k=(\ell,m)$ and define $D_L=\operatorname{diag}(1+\ell_k(\ell_k+1))$. For $v\in\mathcal H_L^3$, use the spectral norm
\begin{equation}
\|v\|_{H^2(\mathbb S^2)}^2
=
\sum_{j=1}^{3}
\sum_{\ell=0}^{L}
\sum_{m=-\ell}^{\ell}
\left(
1+\ell(\ell+1)
\right)^2
\left|
\widehat v_{\ell m}^{(j)}
\right|^2.
\end{equation}

Define the $H^2$-normalized finite-band evaluation operator
\begin{equation}
\label{eq:finite_band_evaluation_operator}
E_{L,S}
=
I_3\otimes
\left(
Y_{L,S}D_L^{-1}
\right).
\end{equation}

\begin{proposition}[Operator factorization]
\label{prop:operator_factorization}
The discrete geometric linearization factor satisfies
\begin{equation}
\label{eq:C_singular_value}
C_{G,L,S}
=
\frac{1}{\sqrt n}
\sigma_{\max}\left(J_{G,L,S}E_{L,S}\right).
\end{equation}
Define
\begin{align}
\chi_{G,L,S}
&=
\sigma_{\max}\left(J_{G,L,S}\right),
\label{eq:chi_geometric_sensitivity}
\\
\beta_{L,S}
&=
\frac{1}{\sqrt n}
\sigma_{\max}\left(E_{L,S}\right),
\label{eq:beta_evaluation}
\end{align}
and
\begin{equation}
\label{eq:rho_coupling}
\rho_{G,L,S}
=
\begin{cases}
\dfrac{
\sigma_{\max}\left(J_{G,L,S}E_{L,S}\right)
}{
\sigma_{\max}\left(J_{G,L,S}\right)
\sigma_{\max}\left(E_{L,S}\right)
},
&
\text{if } \sigma_{\max}\left(J_{G,L,S}\right)
\sigma_{\max}\left(E_{L,S}\right)>0,
\\[2ex]
0,
&
\text{otherwise}.
\end{cases}
\end{equation}
Then
\begin{equation}
\label{eq:C_factorization}
C_{G,L,S}
=
\chi_{G,L,S}\beta_{L,S}\rho_{G,L,S},
\qquad
0\leq \rho_{G,L,S}\leq 1.
\end{equation}
\end{proposition}

\begin{proof}
Let $A\in\mathbb R^{(L+1)^2\times3}$ contain the spherical-harmonic coefficients of $v\in\mathcal H_L^3$, and write $C=D_LA$. Then we have $\|v\|_{H^2} =\|C\|_F$ and $\operatorname{vec}(\mathcal S_Sv) = E_{L,S}\operatorname{vec}(C)$. Since
\begin{equation}
\|Z\|_{2,n}
=
\frac{1}{\sqrt n}
\|\operatorname{vec}(Z)\|_2,
\end{equation}
equation~\eqref{eq:C_singular_value} follows from
\eqref{eq:geometric_linearization_bound}. Equation~\eqref{eq:C_factorization} then follows from \eqref{eq:chi_geometric_sensitivity}--\eqref{eq:rho_coupling}.
\end{proof}

The factors in \eqref{eq:C_factorization} separate the sensitivity of the geometric estimator, the finite-band evaluation scale, and the coupling between the finite-band deformation space and the sensitive directions of the geometric linearization. For two parameterizations $S_0$ and $S_1$ at the same degree $L$, we have
\begin{align}
\frac{C_{G,L,S_1}}{C_{G,L,S_0}}
&=
\frac{\chi_{G,L,S_1}}{\chi_{G,L,S_0}} \cdot
\frac{\beta_{L,S_1}}{\beta_{L,S_0}} \cdot
\frac{\rho_{G,L,S_1}}{\rho_{G,L,S_0}},
\label{eq:C_ratio_factorization}
\\
\Delta\log C_G
&=
\Delta\log\chi_G
+
\Delta\log\beta
+
\Delta\log\rho_G.
\label{eq:log_attribution}
\end{align}

\subsection{Finite-band stability bound}
\label{sec:stability_bound}

For every $p\in\mathcal H_L$, 
\begin{equation} 
\label{eq:spectral_inverse_bound} 
\|p\|_{H^2(\mathbb S^2)} 
\leq \Lambda_L\|p\|_{L^2(\mathbb S^2)}, 
\qquad \Lambda_L:=1+L(L+1). 
\end{equation} 
Thus $\Lambda_L=O(L^2)$.

\begin{theorem}[Finite-band differential stability]
\label{thm:differential_stability_bound}
Under Assumptions~\ref{ass:sampling_stability} and~\ref{ass:geometric_regularization},
\begin{equation}
\label{eq:transfer_bound}
\|T_{G,L,S}z\|_{2,n}
\leq
C_{G,L,S}
\bigl(1+\sqrt{b_{L,S}}\bigr)
\Lambda_L
\|z\|_{W_S}
\end{equation}
for every $S\in\Omega_L$, $G\in\{H,K,\Delta_g r\}$, where $z\in\mathbb R^n$. Using Proposition~\ref{prop:operator_factorization}, the bound can equivalently be written with $C_{G,L,S}=\chi_{G,L,S}\beta_{L,S}\rho_{G,L,S}$. Replacing $C_{G,L,S}$ and $b_{L,S}$ by their uniform bounds gives the corresponding uniform estimate over $S\in\Omega_L$.
\end{theorem}

\begin{proof}
Set $v=\mathcal R_{L,S}B_Nz\in\mathcal H_L^3$. By Lemma~\ref{lem:hyperinterpolation_stability}, \eqref{eq:spectral_inverse_bound}, and $\|B_Nz\|_{W_S}=\|z\|_{W_S}$, we have
\begin{equation}
\|v\|_{H^2}
\leq
\Lambda_L
\bigl(1+\sqrt{b_{L,S}}\bigr)
\|z\|_{W_S}.
\end{equation}
Since $\mathcal S_Sv=Q_{L,S}B_Nz$,
\eqref{eq:transfer_bound} follows from
\eqref{eq:geometric_linearization_bound}.
The factorized and uniform forms follow from
Proposition~\ref{prop:operator_factorization} and the uniform assumptions.
\end{proof}

\subsection{Extension to compact reference manifolds}
\label{sec:general_manifold_extension}

The preceding conditioning mechanism is not specific to the sphere. Throughout this subsection, $H^m(\mathcal N)$ denotes the spectral Sobolev norm
\begin{equation}
\|v\|_{H^m(\mathcal N)}^2
=
\sum_j
(1+\lambda_j)^m
|\widehat v_j|^2.
\end{equation}
Let $(\mathcal N,h)$ be a compact closed Riemannian reference surface, and let
\begin{equation}
-\Delta_h\phi_j=\lambda_j\phi_j,
\qquad
0=\lambda_0\leq\lambda_1\leq\cdots
\end{equation}
be an $L^2(\mathcal N)$-orthonormal Laplace--Beltrami eigenbasis. For a spectral cutoff $\mu>0$, define
\begin{equation}
\mathcal E_\mu
=
\bigoplus_{\lambda_j\leq\mu} E_{\lambda_j},
\end{equation}
where $E_{\lambda_j}$ denotes the full eigenspace associated with $\lambda_j$, and let $P_\mu:L^2(\mathcal N)\longrightarrow\mathcal E_\mu$ be the corresponding spectral projector.

Replacing the spherical-harmonic basis by the eigenfunctions spanning $\mathcal E_\mu$ gives the analogous sampling matrix $Y_{\mu,S}$, reconstruction operator $Q_{\mu,S}$, and sampling factor
\begin{equation}
b_{\mu,S}
=
\lambda_{\max}
\left(
Y_{\mu,S}^T W_S Y_{\mu,S}
\right).
\end{equation}
The differential transfer operator is then defined analogously by
\begin{equation}
T_{G,\mu,S}
=
D\mathbf G_F(X_{\mu,S})Q_{\mu,S}B_N.
\end{equation}

\begin{proposition}[Spectral non-equivariance]
\label{prop:general_spectral_nonequivariance}
Let $\psi:\mathcal N\rightarrow\mathcal N$ be an isometry of
$(\mathcal N,h)$. Then
\begin{equation}
P_\mu T_\psi=T_\psi P_\mu.
\end{equation}
For a general diffeomorphism, this equivariance need not hold. More precisely, if $\psi_t$ is the flow generated by a smooth vector field
$\xi$, then
\begin{equation}
\label{eq:general_commutator}
\left.
\frac{d}{dt}
\left(
T_{\psi_t}^{-1}P_\mu T_{\psi_t}
\right)
\right|_{t=0}
=
[P_\mu,\mathcal L_\xi].
\end{equation}
Thus any nonzero component $(I-P_\mu)\mathcal L_\xi f$ with $f\in\mathcal E_\mu$ produces parameterization dependence of the finite spectral representation.
\end{proposition}

\begin{proof}
Isometries commute with $\Delta_h$ and therefore preserve each Laplace--Beltrami eigenspace, which gives the first statement. Equation~\eqref{eq:general_commutator} follows by differentiating the conjugated projector along the flow.
\end{proof}

The spectral growth appearing in Theorem~\ref{thm:differential_stability_bound} also has a direct manifold analogue. For every $v\in\mathcal E_\mu$ and $m\geq0$,
\begin{equation}
\label{eq:general_spectral_inverse}
\|v\|_{H^m(\mathcal N)}
\leq
(1+\mu)^{m/2}
\|v\|_{L^2(\mathcal N)}.
\end{equation}

\begin{theorem}[Finite-spectral differential stability]
\label{thm:general_manifold_stability}
Assume the analogues of Assumptions~\ref{ass:sampling_stability} and~\ref{ass:geometric_regularization} hold on $(\mathcal N,h)$. Suppose that the linearization of a geometric response $G$ satisfies
\begin{equation}
C^{(m)}_{G,\mu,S}
:=
\sup_{0\neq v\in\mathcal E_\mu^3}
\frac{
\|D\mathbf G_F(X_{\mu,S})[\mathcal S_Sv]\|_{2,n}
}{
\|v\|_{H^m(\mathcal N)}
}
<\infty.
\end{equation}
Then
\begin{equation}
\label{eq:general_manifold_transfer_bound}
\|T_{G,\mu,S}z\|_{2,n}
\leq
C^{(m)}_{G,\mu,S}
\bigl(1+\sqrt{b_{\mu,S}}\bigr)
(1+\mu)^{m/2}
\|z\|_{W_S}.
\end{equation}
\end{theorem}

\begin{proof}
The proof follows that of
Theorem~\ref{thm:differential_stability_bound}, with \eqref{eq:general_spectral_inverse} replacing the spherical-harmonic
inverse estimate.
\end{proof}

\begin{corollary}[Spherical specialization]
\label{cor:spherical_specialization}
For the unit sphere $\mathbb S^2$ equipped with the standard round metric $g_{\mathrm{round}}$ induced by the Euclidean metric on $\mathbb R^3$, the eigenspaces of $-\Delta_{g_{\mathrm{round}}}$ are the spherical-harmonic spaces $\mathcal H_\ell$, with eigenvalues $\lambda_\ell=\ell(\ell+1)$, $\ell=0,1,\ldots$. Hence, for the cutoff $\mu=L(L+1)$,
\begin{equation}
\mathcal E_\mu
=
\bigoplus_{\ell=0}^{L}\mathcal H_\ell
=
\mathcal H_L.
\end{equation}
Taking $m=2$ gives
\begin{equation}
(1+\mu)^{m/2}
=
1+L(L+1)
=
\Lambda_L,
\end{equation}
so Theorem~\ref{thm:general_manifold_stability} reduces to Theorem~\ref{thm:differential_stability_bound}.
\end{corollary}

\begin{remark}
\label{rem:general_manifold_optimization}
The same conditioning-aware formulation may be defined on $(\mathcal N,h)$ using tangent vector fields and the Riemannian exponential map. The present computational framework specializes this construction to $\mathbb S^2$ and spherical-harmonic representations.
\end{remark}

\section{Conditioning-Aware Degree Selection and Parameterization Refinement}
\label{sec:optimization}

\subsection{Differential risk functional}
\label{sec:risk_functional}

Let $z_1,\ldots,z_P\in\mathbb R^n$ be a fixed probe bank, independent of $S$, with nonnegative weights satisfying $\sum_{p=1}^Pw_p=1$. For each $S$, define the probe-energy scale
\begin{equation}
\label{eq:probe_energy_scale}
\nu_{P,S}
=
\left(
\sum_{p=1}^{P}
w_p\|z_p\|_{W_S}^2
\right)^{1/2}.
\end{equation}

For $G\in\{H,K,\Delta_g r\}$, define the nodal amplification field
\begin{equation}
\label{eq:amplification_field}
(A_{G,L,S})_i
=
\left(
\sum_{p=1}^{P}
w_p
\left\|
(T_{G,L,S}z_p)_i
\right\|_2^2
\right)^{1/2}.
\end{equation}

For $\tau\in[0,1)$ and a nonnegative vector $a\in\mathbb R^n$, let $a_{[1]} \geq \cdots\geq a_{[n]}$ denote its decreasing rearrangement and define
\begin{equation}
\label{eq:tail_functional}
\operatorname{Tail}_{\tau}(a)
=
\frac{1}{k_\tau}
\sum_{j=1}^{k_\tau}a_{[j]},
\qquad
k_\tau
=
\max\{1,\lceil(1-\tau)n\rceil\}.
\end{equation}

The response-specific risk is
\begin{equation}
\label{eq:response_risk}
R_{G,L}(S)
=
\operatorname{Tail}_{\tau}(A_{G,L,S}).
\end{equation}
Let $S_0$ be the baseline parameterization and assume $R_{G,L}(S_0)>0$ for each response. Define
\begin{equation}
\label{eq:minimax_risk}
J_L(S)
=
\max_{G\in\{H,K,\Delta_g r\}}
\frac{R_{G,L}(S)}
     {R_{G,L}(S_0)}.
\end{equation}

\begin{corollary}[Tail-risk bound]
\label{cor:tail_risk_bound}
Under the assumptions of Theorem~\ref{thm:differential_stability_bound},
\begin{align}
R_{G,L}(S)
&\leq
\frac{
C_{G,L,S}
\bigl(1+\sqrt{b_{L,S}}\bigr)
\Lambda_L
}{
\sqrt{1-\tau}
}
\nu_{P,S},
\label{eq:tail_risk_bound}
\\
&=
\frac{
\chi_{G,L,S}
\beta_{L,S}
\rho_{G,L,S}
\bigl(1+\sqrt{b_{L,S}}\bigr)
\Lambda_L
}{
\sqrt{1-\tau}
}
\nu_{P,S}.
\label{eq:tail_risk_bound_factorized}
\end{align}
\end{corollary}

\begin{proof}
By \eqref{eq:amplification_field} and Theorem~\ref{thm:differential_stability_bound}, 
\begin{equation}
\|A_{G,L,S}\|_{2,n}^2 
= 
\sum_{p=1}^{P}w_p\|T_{G,L,S}z_p\|_{2,n}^2 
\leq C_{G,L,S}^2(1+\sqrt{b_{L,S}})^2 
\Lambda_L^2\nu_{P,S}^2. 
\end{equation}
Applying the Cauchy--Schwarz inequality on the $k_\tau$ largest entries gives 
\begin{equation}
\operatorname{Tail}_\tau(A_{G,L,S}) 
\leq 
\sqrt{\frac{n}{k_\tau}}\|A_{G,L,S}\|_{2,n} 
\leq 
\frac{\|A_{G,L,S}\|_{2,n}}{\sqrt{1-\tau}}. 
\end{equation}
Combining the two estimates proves
\eqref{eq:tail_risk_bound}; the factorized form
\eqref{eq:tail_risk_bound_factorized}
follows from Proposition~\ref{prop:operator_factorization}.
\end{proof}

The empirical risk measures the response over a finite set of probe directions. To relate this quantity to worst-case differential amplification on a prescribed deformation subspace, define $\mathcal Z_P = \operatorname{span}\{z_1,\ldots,z_P\}$, and let $\Pi_{P,S}$ denote the $W_S$-orthogonal projector onto $\mathcal Z_P$.

Define the probe-frame operator
\begin{equation}
\label{eq:probe_frame_operator}
\mathcal F_{P,S}
=
\sum_{p=1}^{P}
w_p\,z_p\otimes_{W_S}z_p,
\end{equation}
where $(z_p\otimes_{W_S}z_p)z
=
\langle z,z_p\rangle_{W_S}z_p$. The corresponding lower frame bound on
$\mathcal Z_P$ is
\begin{equation}
\label{eq:probe_lower_frame_bound}
\kappa_{P,S}
=
\inf_{\substack{
z\in\mathcal Z_P\\
\|z\|_{W_S}=1
}}
\sum_{p=1}^{P}
w_p
|\langle z,z_p\rangle_{W_S}|^2.
\end{equation}
Assume $\kappa_{P,S}>0$. Equivalently,
\begin{equation}
\label{eq:probe_frame_lower_operator}
\mathcal F_{P,S}|_{\mathcal Z_P}
\succeq
\kappa_{P,S}I.
\end{equation}

For a prescribed deformation subspace $\mathcal U\subset\mathbb R^n$, define the restricted differential
conditioning
\begin{equation}
\label{eq:restricted_conditioning}
\mathcal C^{\mathcal U}_{G,L,S}
=
\sup_{\substack{
0\neq z\in\mathcal U
}}
\frac{
\|T_{G,L,S}z\|_{2,n}
}{
\|z\|_{W_S}
},
\end{equation}
and define the probe-coverage defect by
\begin{equation}
\label{eq:probe_coverage_defect}
\varepsilon_{P,S}(\mathcal U)
=
\left\|
(I-\Pi_{P,S})|_{\mathcal U}
\right\|_{W_S\to W_S}.
\end{equation}

\begin{theorem}[Probe-certified restricted conditioning]
\label{thm:probe_certification}
Under the assumptions of Theorem~\ref{thm:differential_stability_bound}, if $\kappa_{P,S}>0$, then
\begin{equation}
\label{eq:probe_certification_bound}
\mathcal C^{\mathcal U}_{G,L,S}
\leq
\frac{
\Theta_{n,\tau}
}{
\sqrt{\kappa_{P,S}}
}
R_{G,L}(S)
+
C_{G,L,S}
\bigl(1+\sqrt{b_{L,S}}\bigr)
\Lambda_L
\varepsilon_{P,S}(\mathcal U),
\end{equation}
where
\begin{equation}
\label{eq:probe_certification_theta}
\Theta_{n,\tau}
=
\left(
\frac{
k_\tau^2+n-k_\tau
}{
n
}
\right)^{1/2},
\end{equation}
with $k_\tau$ defined in
\eqref{eq:tail_functional}.
\end{theorem}

\begin{proof}
From \eqref{eq:amplification_field},
\begin{equation}
\label{eq:probe_energy_identity}
\sum_{p=1}^{P}
w_p
\|T_{G,L,S}z_p\|_{2,n}^2
=
\|A_{G,L,S}\|_{2,n}^2.
\end{equation}

Let $A_{[1]}\geq\cdots\geq A_{[n]}$ denote the decreasing rearrangement of $A_{G,L,S}$. By definition,
\begin{equation}
\sum_{j=1}^{k_\tau}A_{[j]}
=
k_\tau R_{G,L}(S).
\end{equation}
Moreover, for every $j>k_\tau$,
\begin{equation}
A_{[j]}
\leq
A_{[k_\tau]}
\leq
R_{G,L}(S).
\end{equation}
Therefore,
\begin{equation}
\|A_{G,L,S}\|_{2,n}^2
= \frac{1}{n}
\sum_{j=1}^{n}A_{[j]}^2
\leq
\frac{1}{n}
\left[\left(\sum_{j=1}^{k_\tau}A_{[j]}
\right)^2 + (n-k_\tau)R_{G,L}(S)^2
\right]= \frac{k_\tau^2+n-k_\tau}{n}
R_{G,L}(S)^2.
\label{eq:tail_to_probe_energy_squared}
\end{equation}
Hence,
\begin{equation}
\label{eq:tail_to_probe_energy}
\|A_{G,L,S}\|_{2,n}
\leq
\Theta_{n,\tau}
R_{G,L}(S).
\end{equation}

Let $T_{\mathcal Z}=T_{G,L,S}|_{\mathcal Z_P}$, with the input space equipped with the $W_S$ inner product and the response space with the normalized Euclidean inner product induced by $\|\cdot\|_{2,n}$. Since
\eqref{eq:probe_frame_lower_operator} holds on
$\mathcal Z_P$,
\begin{equation}
\sum_{p=1}^{P}
w_p
\|T_{G,L,S}z_p\|_{2,n}^2
=
\operatorname{tr}
\left(
T_{\mathcal Z}
\mathcal F_{P,S}
T_{\mathcal Z}^{\ast}
\right)
\geq
\kappa_{P,S}
\|T_{\mathcal Z}\|_{\mathrm{HS}}^2
 \geq
\kappa_{P,S}
\|T_{\mathcal Z}\|_{\mathrm{op}}^2.
\label{eq:frame_operator_bound}
\end{equation}
Combining
\eqref{eq:probe_energy_identity},
\eqref{eq:tail_to_probe_energy},
and
\eqref{eq:frame_operator_bound}
gives
\begin{equation}
\label{eq:probe_span_operator_bound}
\|T_{G,L,S}|_{\mathcal Z_P}\|_{\mathrm{op}}
\leq
\frac{
\Theta_{n,\tau}
}{
\sqrt{\kappa_{P,S}}
}
R_{G,L}(S).
\end{equation}

For $z\in\mathcal U$ with $\|z\|_{W_S}=1$, write $z=\Pi_{P,S}z+(I-\Pi_{P,S})z$. Applying \eqref{eq:probe_span_operator_bound} to the first term and Theorem~\ref{thm:differential_stability_bound} to the second, together with $\|\Pi_{P,S}z\|_{W_S}\leq1$ and the definition of $\varepsilon_{P,S}(\mathcal U)$, gives
\begin{equation}
\|T_{G,L,S}z\|_{2,n}
\leq
\frac{\Theta_{n,\tau}}{\sqrt{\kappa_{P,S}}}
R_{G,L}(S)
+
C_{G,L,S}
\bigl(1+\sqrt{b_{L,S}}\bigr)
\Lambda_L
\varepsilon_{P,S}(\mathcal U).
\end{equation}
Taking the supremum over all
$z\in\mathcal U$
with
$\|z\|_{W_S}=1$
proves
\eqref{eq:probe_certification_bound}.
\end{proof}

\begin{remark}
\label{rem:probe_certification}
The lower frame bound $\kappa_{P,S}$ and the coverage defect $\varepsilon_{P,S}(\mathcal U)$ describe two distinct limitations of finite-probe evaluation. The former measures directional degeneracy within the probe span, whereas the latter measures the portion of the prescribed deformation space not represented by that span. In particular, if $\mathcal U\subseteq\mathcal Z_P$, then $\varepsilon_{P,S}(\mathcal U)=0$ and
\begin{equation}
\label{eq:probe_certification_exact_coverage}
\mathcal C^{\mathcal U}_{G,L,S}
\leq
\frac{
\Theta_{n,\tau}
}{
\sqrt{\kappa_{P,S}}
}
R_{G,L}(S).
\end{equation}
Thus, when the probe frame is nondegenerate and spans the prescribed deformation space, the finite-probe tail risk provides an explicit bound on the restricted worst-case differential amplification.
\end{remark}

\subsection{Fidelity-constrained spectral degree selection}
\label{sec:adaptive_degree}

The spectral degree controls both reconstruction fidelity and differential sensitivity. Increasing $L$ enlarges the approximation space but also increases the factor $\Lambda_L=1+L(L+1)$ in Theorem~\ref{thm:differential_stability_bound}. We therefore select $L$ by minimizing differential risk subject to a surface-dependent fidelity constraint, as summarized in Figure~\ref{fig:conditioning_framework}.

Let $\mathcal L=\{L\in\mathcal L_0:(L+1)^2\leq n\}$ denote the candidate degrees. For each $L\in\mathcal L$, define the normalized reconstruction error
\begin{equation}
\label{eq:degree_reconstruction_error}
E_L(S)
=
\frac{\|V-X_{L,S}\|_F}{\|V\|_F}.
\end{equation}

The fidelity constraint must account for the geometry of the individual surface. We therefore determine its tolerance from a pilot scan over the candidate degrees. Define
\begin{equation}
\label{eq:degree_pilot_score}
\mathcal S_{\mathrm{deg}}(L;S)
=
w_f\widehat E_L(S)
+
w_s\widehat D_L(S)
+
w_c\widehat{\mathcal C}_L(S)
+
w_pP_L(S),
\end{equation}
where $\widehat E_L$, $\widehat D_L$, and $\widehat{\mathcal C}_L$ are normalized measures of reconstruction error, inter-degree geometric variation, and inter-degree curvature variation, respectively, and $P_L$ penalizes localized reconstruction irregularities. The weights are prescribed globally. The pilot score calibrates fidelity but is not the final selection objective.

Let $\mathcal L_{\mathrm{adm}}(S)
\subseteq
\mathcal L$ denote the degrees satisfying the prescribed reconstruction nondegeneracy and spike-control conditions. Define
\begin{equation}
\label{eq:degree_pilot_selection}
L_{\mathrm{fid}}(S)
=
\arg\min_{L\in\mathcal L_{\mathrm{adm}}(S)}
\mathcal S_{\mathrm{deg}}(L;S),
\end{equation}
and set
\begin{equation}
\label{eq:adaptive_fidelity_tolerance}
\varepsilon_{\mathrm{fid}}(S)
=
(1+\eta)
E_{L_{\mathrm{fid}}(S)}(S),
\end{equation}
with $\eta=0$ in the reported experiments. Thus, $L_{\mathrm{fid}}$ calibrates the retained reconstruction accuracy and need not equal the final selected degree.

The differential risks are evaluated using the same perturbation bank for all candidate degrees. Let $L_{\mathrm{ref}}(S)$ denote the smallest degree in $\mathcal L_{\mathrm{adm}}(S)$ and define
\begin{equation}
\label{eq:normalized_degree_risk}
\gamma_G(S)
=
R_{G,L_{\mathrm{ref}}(S)}(S),
\qquad
\widetilde R_{G,L}(S)
=
\frac{R_{G,L}(S)}{\gamma_G(S)}.
\end{equation}
The combined degree-dependent risk is
\begin{equation}
\label{eq:combined_degree_risk}
\mathcal R_L(S)
=
\max_{G\in\{H,K,\Delta_g r\}}
\widetilde R_{G,L}(S).
\end{equation}

Thus, the selected degree minimizes differential risk among admissible representations satisfying the calibrated fidelity tolerance.

The construction separates fidelity calibration from conditioning-aware degree selection. The pilot stage determines the reconstruction accuracy that must be retained, whereas the final constrained problem selects the degree with the smallest differential risk among the admissible representations satisfying that requirement. This separation is consistent with the general principle of constrained parameter selection in numerical regularization~\cite{hansen1992lcurve,engl1996regularization}. If the feasible set is empty, the configuration is excluded from the subsequent refinement. The selected degree $L^\ast$ is fixed throughout the parameterization optimization.

Algorithm~\ref{alg:degree_selection} summarizes the fidelity-constrained spectral degree selection procedure. The same training probes are reused for all candidate degrees so that the risk comparisons are paired. If multiple candidates have numerically identical pilot scores, the largest degree is selected for fidelity calibration. Ties in the final differential risk are resolved in favor of the smallest feasible degree.

\begin{algorithm}[tbp]
\caption{Fidelity-constrained spectral degree selection}
\label{alg:degree_selection}
\begin{algorithmic}[1]
\Require Mesh $(V,\mathcal F)$, baseline spherical map $S_0$, candidate
degree set $\mathcal L_0$, training probes, and admissibility parameters
\Ensure Selected degree $L^\ast$, or a failure status

\State Retain
$\mathcal L=\{L\in\mathcal L_0:(L+1)^2\leq n\}$.

\For{each $L\in\mathcal L$}
    \State Construct the finite spherical-harmonic reconstruction
    $X_{L,S_0}$ and compute the reconstruction error $E_L(S_0)$.
    \State Compute $\mathcal S_{\mathrm{deg}}(L;S_0)$ and test admissibility.
    \State Check reconstruction nondegeneracy and spike-control conditions.
    \State Evaluate $R_{G,L}(S_0)$ for
    $G\in\{H,K,\Delta_g r\}$ using the common training-probe bank.
\EndFor

\State Form the admissible set
$\mathcal L_{\mathrm{adm}}(S_0)$.

\If{no admissible candidate with finite pilot score exists}
    \State \Return failure
\EndIf

\State Select $L_{\mathrm{fid}}$ by minimizing the pilot score over
$\mathcal L_{\mathrm{adm}}(S_0)$.

\State Set
$\varepsilon_{\mathrm{fid}}
=(1+\eta)E_{L_{\mathrm{fid}}}(S_0)$.

\State Set $\gamma_G(S_0)$ using the smallest admissible degree with finite response risk, and form $\mathcal R_L(S_0)$.

\State Form the fidelity-feasible set
\[
\mathcal L_{\mathrm{feasible}}(S_0)
=
\{L\in\mathcal L_{\mathrm{adm}}(S_0):
E_L(S_0)\leq\varepsilon_{\mathrm{fid}}\}.
\]

\If{$\mathcal L_{\mathrm{feasible}}(S_0)$ is empty}
    \State \Return failure
\EndIf

\State \Return the smallest degree attaining the minimum of
$\mathcal R_L(S_0)$ over $\mathcal L_{\mathrm{feasible}}(S_0)$.
\end{algorithmic}
\end{algorithm}

\subsection{Constrained parameterization refinement}
\label{sec:param_model}

Let $S_0=(s_1^0,\ldots,s_n^0)$ be the baseline spherical parameterization. Consider the finite-dimensional tangent field
\begin{equation}
\label{eq:tangent_deformation}
\xi_c
=
\sum_{m=1}^{M}c_mB_m,
\qquad
c=(c_1,\ldots,c_M)^T\in\mathbb R^M,
\end{equation}
where
$B_1,\ldots,B_M$
are prescribed smooth tangent vector fields on $\mathbb S^2$.
The deformed spherical nodes are
\begin{equation}
\label{eq:spherical_update}
S(c)
=
\operatorname{Exp}_{S_0}(\xi_c),
\end{equation}
where the exponential map is applied pointwise.

In Stage~2 of Figure~\ref{fig:conditioning_framework}, the selected degree $L^\ast$ is fixed and the spherical parameterization is refined by minimizing the worst-component differential risk,
\begin{equation}
\label{eq:param_optimization}
\min_{c\in\mathbb R^M}
J_{L^\ast}(S(c))
\qquad
\text{subject to}
\qquad
S(c)\in\Omega_{L^\ast}.
\end{equation}
Thus, changes in the objective measure conditioning improvements within a fixed finite spectral representation rather than changes in spectral resolution.

The training-probe bank remains fixed during refinement. Uniform weights define the acceptance objective, whereas iteration-dependent weights are used only to construct search directions. At iteration $k$, the probes are ranked according to their largest
response-specific individual risk, normalized by the corresponding
uniform-bank baseline risk. The highest-ranked probes receive increased
weights. If $w^{(k)}$ denotes these iteration-dependent weights, the
search objective is
\begin{equation}
\label{eq:weighted_search_objective}
\widehat J_k^{\mathrm{search}}(c)
=
\max_{G\in\{H,K,\Delta_g r\}}
\frac{\widehat R_G(S(c);w^{(k)})}
{\widehat R_G(S_0;w^{(k)})}.
\end{equation}
The reweighted objective is used only to construct search directions.
Candidate acceptance is always evaluated using the complete uniform
training-probe bank.

The tangent basis is constructed once at $S_0$ from gradients and tangential rotations of real spherical harmonics. Basis fields are normalized by their vertexwise RMS magnitude; smoothed response and curvature fields provide additional projected directions.

Let
$D_k=[d_{k,1},\ldots,d_{k,q_k}]$
be the matrix of coefficient-space search directions. Directional
derivatives of the reweighted objective are approximated by centered
finite differences,
\begin{equation}
\label{eq:objective_fd}
(v_k)_j
=
\frac{
\widehat J_k^{\mathrm{search}}(c_k+h_kd_{k,j})
-
\widehat J_k^{\mathrm{search}}(c_k-h_kd_{k,j})
}{2h_k}.
\end{equation}
The directional derivatives are mapped back to coefficient space by the
regularized least-squares system
\begin{equation}
\label{eq:regularized_direction_reconstruction}
g_k
=
D_k(D_k^TD_k+\lambda I)^{-1}v_k.
\end{equation}
Because the maximum and tail-risk operators may be nonsmooth, $g_k$ is
used as a structured search estimate and is not interpreted as an exact
gradient.

Let $\xi_{g_k}$ be the tangent field represented by $g_k$. The proposed
coefficient step is normalized by its vertexwise root-mean-square magnitude,
and is reduced if necessary to satisfy the maximum vertexwise displacement
constraint. Trial maps are generated from \eqref{eq:tangent_deformation}--\eqref{eq:spherical_update}.

Algorithm~\ref{alg:parameterization_refinement} summarizes the procedure of the fixed-degree conditioning-aware parameterization refinement.

\begin{algorithm}[h!]
\caption{Fixed-degree conditioning-aware parameterization refinement}
\label{alg:parameterization_refinement}
\begin{algorithmic}[1]
\Require Mesh $(V,\mathcal F)$, baseline map $S_0$, selected degree $L^\ast$,
fixed training probes, geometric constraints, and optimization parameters
\Ensure Refined spherical map $S^\ast$

\State Construct the spectral tangent basis at $S_0$; set
$c_0=0$, $q=0$, and $\widehat J(c_0)=1$.

\For{$k=1,\ldots,k_{\max}$}
    \State Form $w^{(k)}$ and $D_k$, compute \eqref{eq:objective_fd},
    and obtain $g_k$ from \eqref{eq:regularized_direction_reconstruction}.
    \State Set $\mathrm{accepted}=\mathrm{false}$.

    \If{$\|\xi_{g_k}\|_{\mathrm{RMS}}$ is finite and nonzero}
        \State Normalize and cap the coefficient step $p_k$.
        \For{$j=0,\ldots,b_{\max}-1$}
            \State Set $c'=c_k+2^{-j}p_k$, construct $S(c')$, and test
            the geometric constraints.
            \If{$S(c')$ is feasible}
                \State Evaluate all three response risks using the uniform
                training-probe bank.
                \If{$\widehat J(c')<\widehat J(c_k)$ and
                $\widehat R_G(S(c');\mathbf 1/P)
                \leq\widehat R_G(S_0;\mathbf 1/P)$ for every $G$}
                    \State Set $c_{k+1}=c'$,
                    $\mathrm{accepted}=\mathrm{true}$, and \textbf{break}.
                \EndIf
            \EndIf
        \EndFor
    \EndIf

    \If{$\mathrm{accepted}$}
        \State Set $q=0$.
    \Else
        \State Set $q=q+1$ and $c_{k+1}=c_k$.
    \EndIf

    \If{$q\geq q_{\max}$}
        \State \textbf{break}.
    \EndIf
\EndFor

\State \Return the final accepted map $S^\ast$.
\end{algorithmic}
\end{algorithm}

A trial update is accepted only if it satisfies the geometric constraints, strictly decreases the complete uniform-probe objective, and does not increase any individual response risk relative to the baseline. The implementation uses zero risk tolerance. If a trial violates a geometric constraint or fails the risk test, the step is reduced by a factor of two and retested. 

The procedure terminates after the maximum number of iterations or after a prescribed number of consecutive iterations without an accepted update. This counter also includes iterations with a negligible or nonfinite structured search estimate. 
Independent hold-out probes are excluded from degree selection, direction construction, and step acceptance, and are used only for final evaluation.

\section{Numerical Setup and Verification}
\label{sec:numerical_experiments}
We evaluate the proposed bounds and estimators on 39 public genus-zero closed meshes from the TU/e collection~\cite{tuealga_meshes2026}. We consider conformal~\cite{ChoiLamLui2015}, Tutte~\cite{tutte1963draw}, and area-preserving~\cite{LyuLuiChoi2024} baseline spherical maps, giving 117 surface–parameterization configurations. Unless stated otherwise, family-wise statistics are computed over the 39 meshes within each mapping family. This section first verifies sampling and differential-estimator behavior before reporting the parameterization-refinement results in Section~\ref{sec:conditioning_results}.

\subsection{Sampling and differential stability}
\label{sec:a1}
\label{sec:a2}

\begin{figure}[t]
\centering
\includegraphics[width=\textwidth]{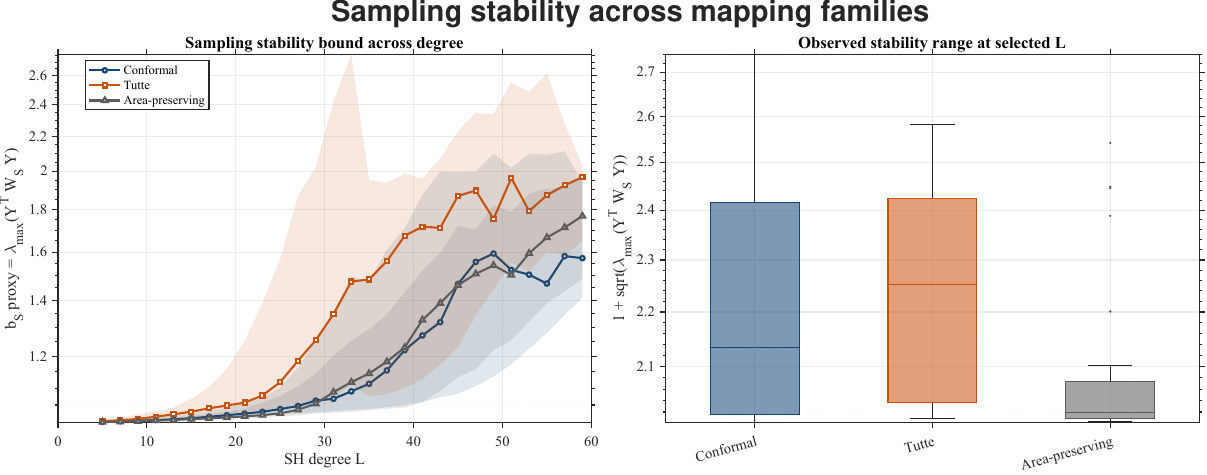}
\caption{\textbf{Sampling stability across SH degrees and mapping families.} The left panel shows $b_{L,S}$ as a function of SH degree, and the right panel shows the corresponding reconstruction factor $1+\sqrt{b_{L,S}}$ at the selected degrees.}
\label{fig:a1_upper_sampling}
\end{figure}

Figure~\ref{fig:a1_upper_sampling} reports the sampling factor $b_{L,S}$ defined in \eqref{eq:sampling_constant} and the corresponding reconstruction factor $1+\sqrt{b_{L,S}}$.

\begin{figure}[t]
\centering
\includegraphics[width=\textwidth]{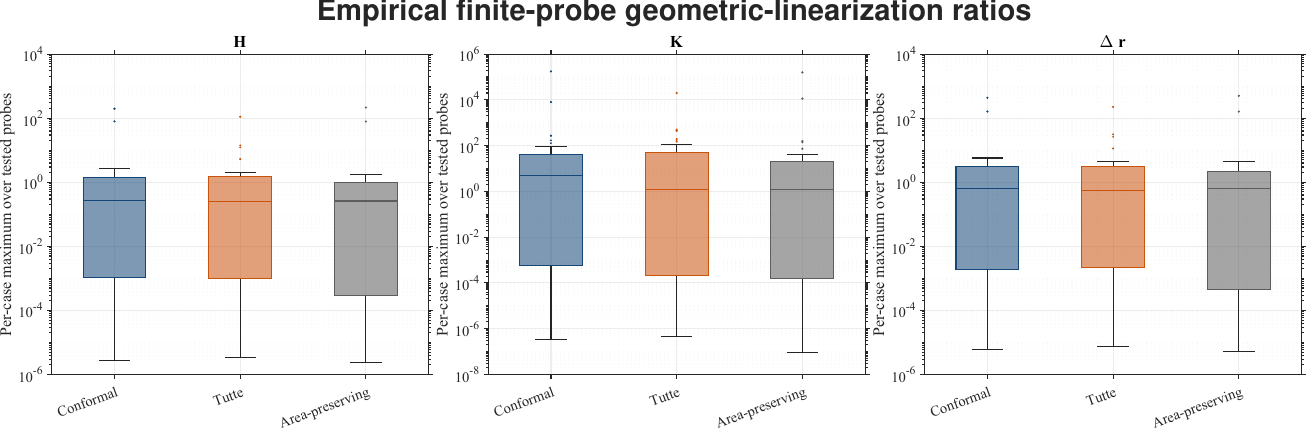}
\caption{\textbf{Empirical finite-probe geometric-linearization ratios.} Here we report the maximum finite-probe differential amplification across mapping families for mean curvature, Gaussian curvature, and the Laplace--Beltrami coordinate response.}
\label{fig:a2_transfer}
\end{figure}

The differential response is then evaluated using normalized perturbation probes. For a probe $z$, define the finite-probe amplification ratio
\begin{equation}
\label{eq:empirical_linearization_ratio}
\eta_{G,L,S}(z)=\frac{\|T_{G,L,S}z\|_{2,n}}{\|\mathcal{R}_{L,S}B_Nz\|_{H^2(\mathbb{S}^2)}}.
\end{equation}
For each surface and geometric response, the maximum ratio over the tested probes is reported in Figure~\ref{fig:a2_transfer}. All observed ratios are finite, with the largest variability occurring for Gaussian curvature.

\subsection{Numerical consistency of the differential estimator}
\label{sec:a4}

\begin{figure}[t]
\centering
\includegraphics[width=\textwidth]{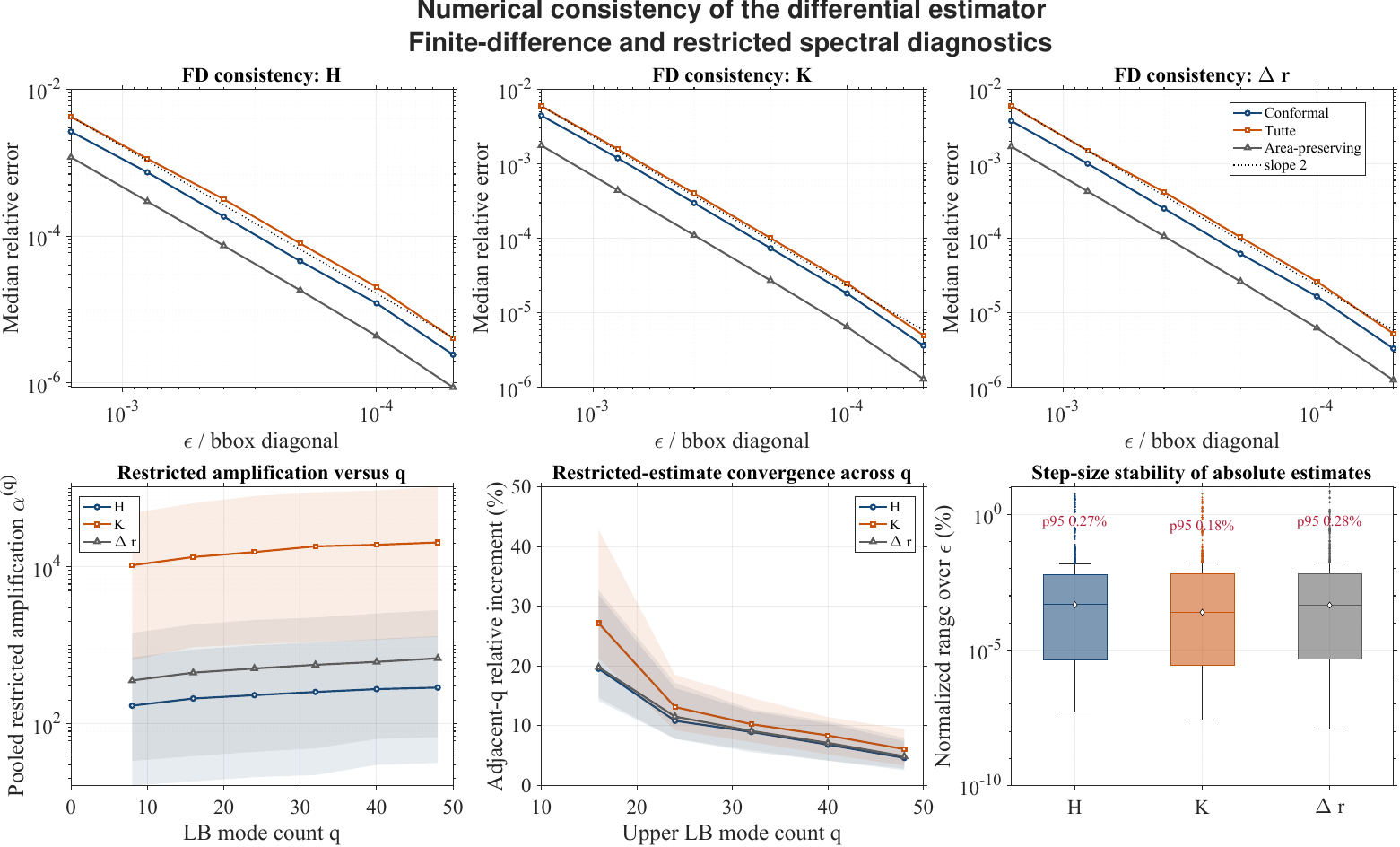}
\caption{\textbf{Numerical consistency of the differential estimator.} The top row shows centered finite-difference convergence for $H$, $K$, and $\Delta_g r$. The bottom row shows the restricted amplification across Laplace--Beltrami probe-subspace dimensions and finite-difference step sizes.}
\label{fig:a4_consistency}
\end{figure}

For the numerical-consistency study, the action of $T_{G,L,S}$ is approximated by centered finite differences. As shown in Figure~\ref{fig:a4_consistency}, across the tested geometric responses and parameterization families, the fitted log--log convergence orders range from $1.903$ to $2.067$, with $R^2$ values between $0.99902$ and $0.99971$, consistent with second-order centered finite-difference behavior over the tested step-size range.

Dependence on the perturbation space is further examined by restricting the probes to the first $q$ Laplace--Beltrami modes (Figure~\ref{fig:a4_consistency}). For each $q$, the largest singular value of the resulting response matrix is computed. As the probe subspace is enlarged, the estimated amplification increases while the relative increments between successive values of $q$ decrease, suggesting stabilization of the restricted estimate as the probe space grows.

\section{Experimental Results}
\label{sec:conditioning_results}
This section evaluates the proposed fidelity-constrained degree selection and fixed-degree parameterization refinement. We first describe the implementation protocol and then examine the selected spectral degrees and the geometry of the refinement. We next evaluate the improvement on independent hold-out probes and across perturbation-frequency bands. Finally, we analyze the factorized geometric term and compare the differential-stability changes with conventional angle, area, and
reconstruction-quality measures.

\subsection{Implementation protocol}
\label{sec:implementation_protocol}

For each surface--parameterization configuration, the spectral degree $L^\ast$ is selected from the baseline parameterization $S_0$ using the fidelity-constrained criterion in Section~\ref{sec:adaptive_degree}. The selected degree is then fixed throughout the parameterization refinement in Section~\ref{sec:param_model}.

Two disjoint probe banks are used throughout the experiments. The refinement objective is evaluated using $32$ training probes. An additional bank of $64$ hold-out probes is generated independently for each surface--parameterization configuration and is reserved exclusively for the final evaluation. The hold-out probes are not used in spectral-degree selection, candidate-direction generation, finite-difference step acceptance, or any other optimization decision. For each response $G\in\{H,K,\Delta_g r\}$, define the training risk ratio
\begin{equation}
\label{eq:training_risk_ratio}
R_G^{\mathrm{train}}
=
\frac{R_{G,L^\ast}^{\mathrm{train}}(S^\ast)}
{R_{G,L^\ast}^{\mathrm{train}}(S_0)},
\end{equation}
where $S^\ast$ denotes the refined parameterization. The corresponding percentage improvement is $I_G^{\mathrm{train}}=100(1-R_G^{\mathrm{train}})\%$.
For either probe bank
$b\in\{\mathrm{train},\mathrm{hold}\}$, define the combined risk ratio and improvement by
\begin{equation}
R_{\mathrm{comb}}^{b}
=
\max_{G\in\{H,K,\Delta_g r\}} R_G^{b},
\qquad
I_{\mathrm{comb}}^{b}
=
100\left(1-R_{\mathrm{comb}}^{b}\right)\%.
\end{equation}
Equivalently, the combined improvement is the smallest response-specific percentage improvement. The same definitions apply to the hold-out bank. Representative examples illustrate the selection and refinement mechanisms, whereas cohort-level conclusions use all valid configurations.

\subsection{Adaptive degree selection}
\label{sec:adaptive_degree_selection}

\begin{figure}[t]
\centering
\includegraphics[width=\linewidth]{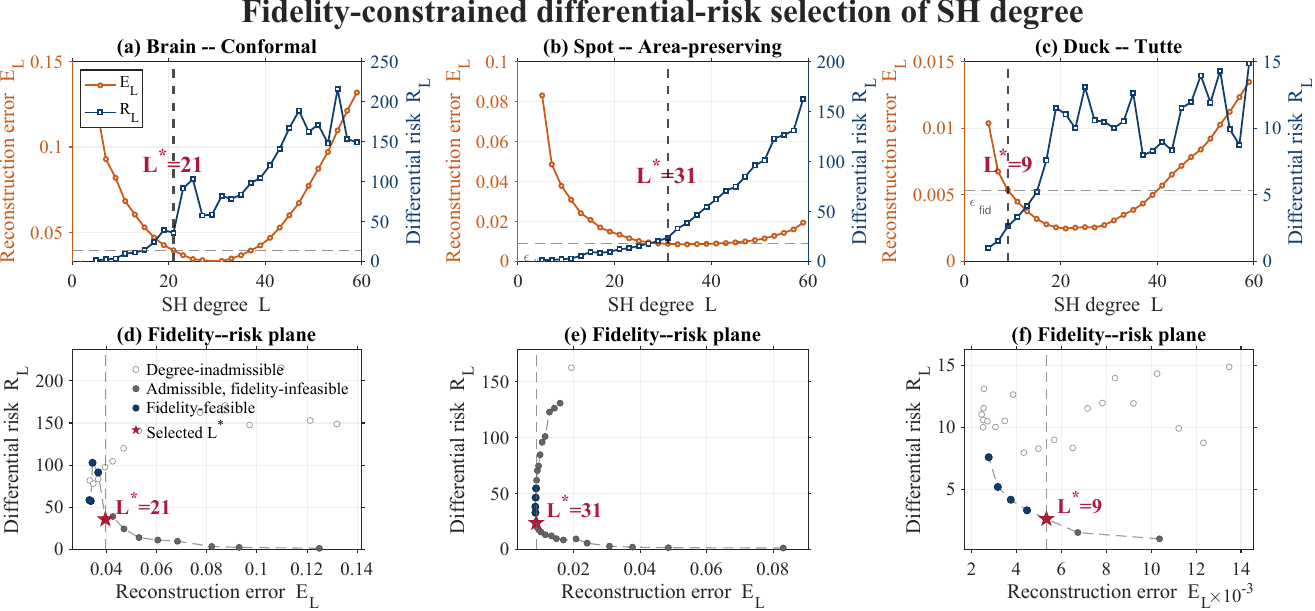}
\caption{\textbf{Fidelity-constrained differential-risk selection of the SH degree.}
For Brain--conformal, Spot--area-preserving, and Duck--Tutte, the upper panels show the reconstruction error $E_L$ and normalized differential risk $\mathcal R_L$ over the candidate degrees. The dashed line denotes the adaptive fidelity tolerance $\varepsilon_{\mathrm{fid}}$, and the star denotes the selected degree $L^\ast$. The lower panels show the same candidates in the fidelity--risk plane, separated according to degree admissibility and the fidelity constraint.}
\label{fig:L_tradeoff}
\end{figure}

Figure~\ref{fig:L_tradeoff} illustrates the fidelity-constrained degree-selection procedure in Algorithm~\ref{alg:degree_selection} for Brain--conformal, Spot--area-preserving, and Duck--Tutte, with $\eta=0$.

\begin{figure}[!htbp]
\centering
\includegraphics[width=0.9\linewidth]{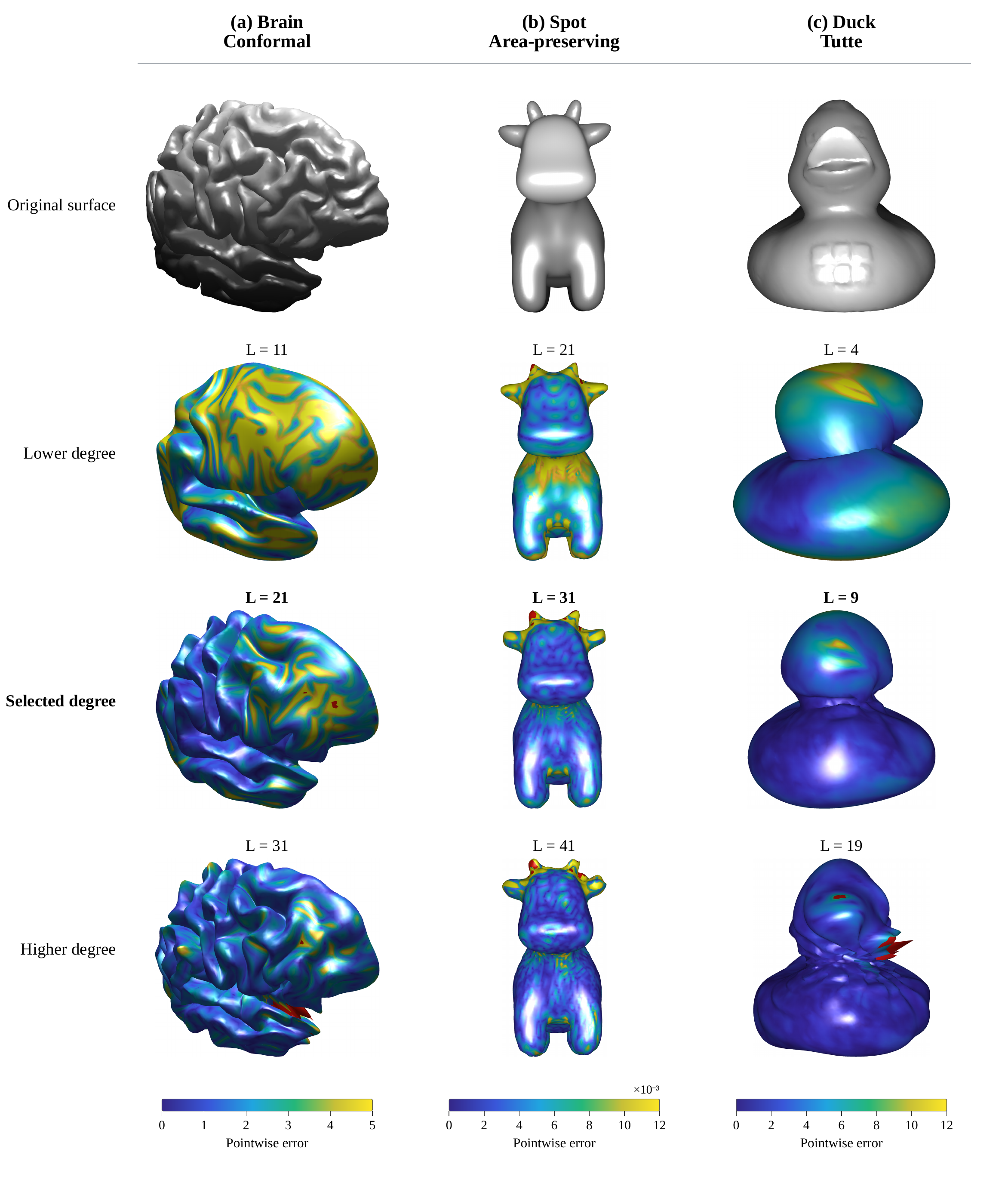}
\caption{\textbf{Finite-degree reconstructions for the representative degree-selection examples.} Each row compares the input surface with reconstructions at three spectral degrees. Surface color represents pointwise reconstruction error on a common scale within each row. Red regions indicate neighborhoods seeded by vertices whose edge stretch exceeds the fivefold admissibility threshold; the highlighted neighborhoods are expanded by five mesh-adjacency rings for visualization.}
\label{fig:degree_reconstruction_comparison}
\end{figure}

Figure~\ref{fig:degree_reconstruction_comparison} shows the corresponding finite-degree reconstructions. Global reconstruction error alone does not identify all inadmissible degrees: a higher-degree reconstruction may reduce $E_L$ while introducing a localized geometric spike. This behavior is visible in the Brain example, where a higher-degree candidate has lower global reconstruction error but violates the prescribed edge-stretch criterion. The spike-control condition therefore excludes localized degeneracies that are not captured by $E_L$ alone.

\subsection{Geometry of the parameterization refinement}
\label{sec:local_parameterization_refinement}
At fixed $L^\ast$, the refinement redistributes spherical sampling
nodes while leaving the input mesh unchanged.

\begin{figure}[!htbp]
\centering
\includegraphics[width=0.92\linewidth]{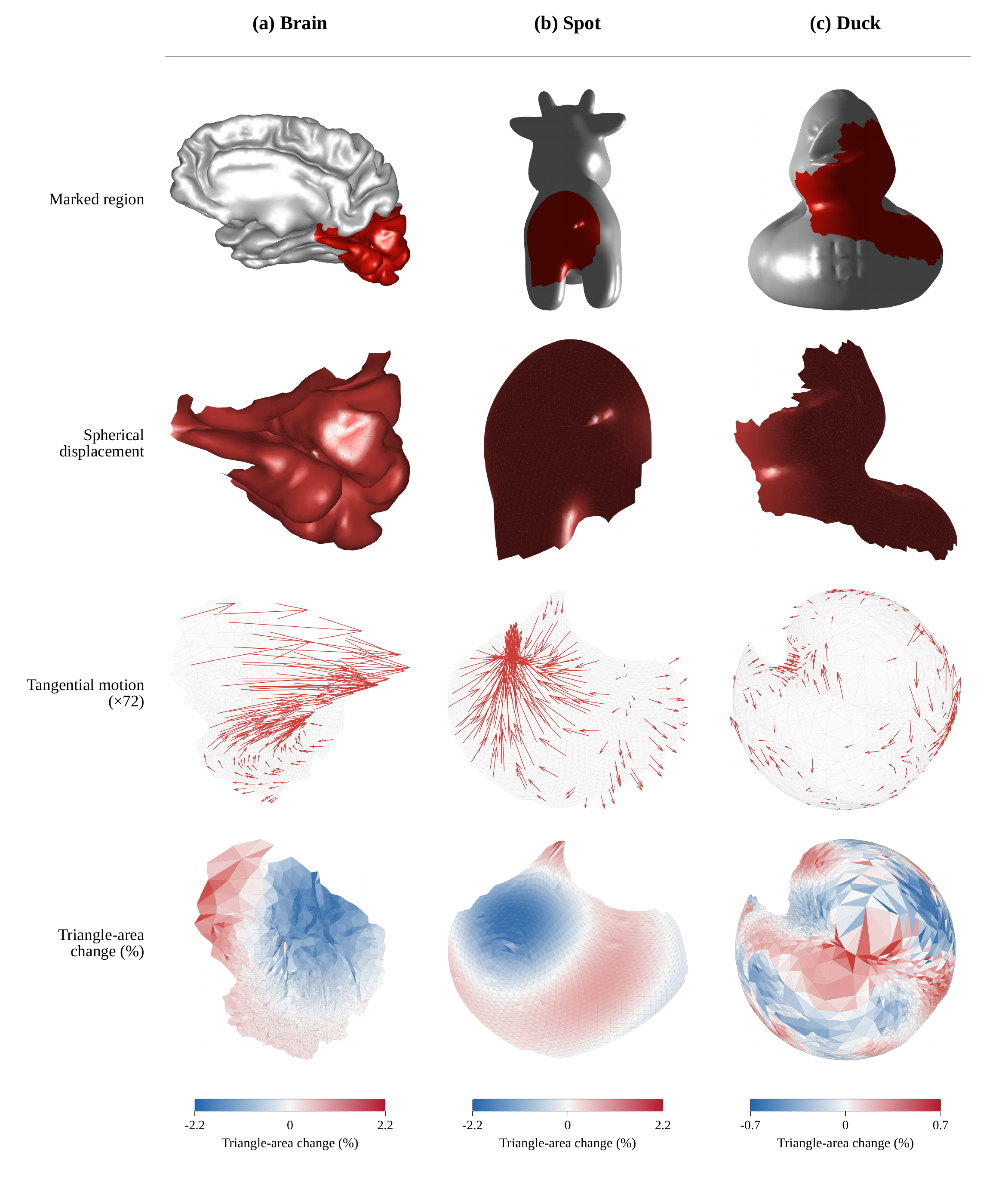}
\caption{\textbf{Local spherical-parameterization refinement for Brain, Spot, and Duck.}
Rows correspond to the three representative cases. Columns show the marked surface region, spherical displacement magnitude, tangential displacement field, and relative change in spherical triangle area.}
\label{fig:local_mapping_3x4}
\end{figure}

Figure~\ref{fig:local_mapping_3x4} shows that the refinement is spatially nonuniform. Brain exhibits a relatively localized displacement field, Spot a broader coherent redistribution, and Duck a more heterogeneous pattern. The triangle-area changes show neighboring regions of expansion and contraction, indicating a local redistribution of sampling nodes on the sphere.

\subsection{Generalization of differential-stability improvement}
\label{sec:Differential_stability}

Generalization is assessed with respect to perturbation realizations, geometric responses, and spectral frequency bands. Tables~\ref{tab:training_improvement} and~\ref{tab:training_holdout_consistency} compare the reductions obtained from the $32$ training probes with those from $64$ independently generated hold-out probes.

\begin{table}[t]
\footnotesize
\caption{Combined differential-stability improvement on the 32 training
perturbation probes. Values are reported as median [interquartile range],
$P_{90}$ (maximum), and the number of cases with positive improvement.}
\label{tab:training_improvement}
\centering
\setlength{\tabcolsep}{5pt}
\renewcommand{\arraystretch}{1.08}

\begin{tabular}{lccc}
\toprule
Mapping &
Median [IQR] (\%) &
$P_{90}$ (max) (\%) &
Improved cases \\
\midrule
Conformal
& 0.81 [0.35, 1.26]
& 1.74 (3.89)
& 38/39 (97.4\%) \\

Tutte
& 0.82 [0.33, 1.59]
& 2.28 (11.91)
& 38/39 (97.4\%) \\

Area-preserving
& 0.50 [0.16, 0.97]
& 1.76 (3.95)
& 38/39 (97.4\%) \\
\bottomrule
\end{tabular}
\end{table}

\begin{table}[t]
\footnotesize
\caption{Agreement between training and independent 64-probe hold-out evaluation. The confidence interval and $p$-value are from the exact binomial interval and two-sided sign test for positive hold-out improvement. Spearman's $\rho$ compares case-wise training and hold-out improvements. The final column reports the median [interquartile range] of $100(R_{\mathrm{hold}}-R_{\mathrm{train}})$ in percentage points.}
\label{tab:training_holdout_consistency}
\centering
\setlength{\tabcolsep}{4.5pt}
\renewcommand{\arraystretch}{1.10}

\begin{tabular}{lccccc}
\toprule
Mapping &
\shortstack{Improved\\cases} &
95\% CI &
$p$-value &
$\rho$ &
\shortstack{Gap\\median [IQR] (pp)} \\
\midrule
Conformal
& 38/39 (97.4\%)
& [86.5, 99.9]\%
& $1.46\times10^{-10}$
& 0.987
& 0.04 [-0.01, 0.13] \\

Tutte
& 38/39 (97.4\%)
& [86.5, 99.9]\%
& $1.46\times10^{-10}$
& 0.990
& 0.03 [-0.03, 0.09] \\

Area-preserving
& 38/39 (97.4\%)
& [86.5, 99.9]\%
& $1.46\times10^{-10}$
& 0.981
& 0.02 [-0.02, 0.10] \\
\bottomrule
\end{tabular}
\end{table}

Combined improvement remains positive on independent hold-out probes in 38 of 39 configurations within each mapping family (Table~\ref{tab:training_holdout_consistency}). Training and hold-out improvements have Spearman correlations of 0.987, 0.990, and 0.981 for conformal, Tutte, and area-preserving maps, respectively. These results support transfer to unseen perturbation realizations within the evaluated probe model.

Transfer beyond the responses included in the minimax objective is evaluated using the principal curvatures $k_1$ and $k_2$ as secondary hold-out quantities.

\begin{table}[t]
\footnotesize
\caption{Secondary differential responses on the independent hold-out probes. Improvements are reported in percent as median [interquartile range] and $P_{90}$. The principal-curvature responses are not components of the primary $\{H,K,\Delta_g r\}$ minimax objective.}
\label{tab:secondary_holdout}
\centering
\setlength{\tabcolsep}{5pt}
\renewcommand{\arraystretch}{1.10}

\begin{tabular}{lccccc}
\toprule
Mapping &
$N$ &
\shortstack{$k_1$\\median [IQR]} &
\shortstack{$k_1$\\$P_{90}$} &
\shortstack{$k_2$\\median [IQR]} &
\shortstack{$k_2$\\$P_{90}$} \\
\midrule
Conformal
& 39
& 0.60 [-0.15, 1.53]
& 1.95
& 0.64 [-0.05, 1.23]
& 2.06 \\

Tutte
& 39
& 0.88 [0.17, 1.88]
& 2.42
& 0.98 [0.07, 1.44]
& 2.47 \\

Area-preserving
& 39
& 0.41 [0.19, 0.73]
& 1.70
& 0.29 [0.01, 0.76]
& 2.30 \\
\bottomrule
\end{tabular}
\end{table}

The principal-curvature responses also show positive median improvements, although they are not included in the objective (Table~\ref{tab:secondary_holdout}). These results are consistent with changes in reconstructed geometry shared by the curvature responses, but do not establish improvement for arbitrary differential quantities. Generalization across perturbation scales is evaluated using independent probes restricted to low-, mid-, and high-frequency Laplace--Beltrami spectral bands.

\begin{table}[t]
\footnotesize
\caption{Generalization across Laplace--Beltrami perturbation bands.
Combined hold-out improvement is reported as median [interquartile range] in percent. The final column gives the number and percentage of cases with
positive improvement.}
\label{tab:lb_frequency_generalization}
\centering
\setlength{\tabcolsep}{6pt}
\renewcommand{\arraystretch}{1.08}

\begin{tabular}{llccc}
\toprule
Mapping &
LB band &
$N$ &
Median [IQR] (\%) &
Improved cases \\
\midrule
Conformal
& Low  & 39 & 0.19 [-0.15, 0.55] & 23/39 (59.0\%) \\
& Mid  & 39 & 0.20 [-0.03, 0.75] & 26/39 (66.7\%) \\
& High & 39 & 0.28 [-0.01, 0.70]  & 29/39 (74.4\%) \\

\addlinespace[3pt]
Tutte
& Low  & 39 & 0.00 [-0.40, 0.54] & 19/39 (48.7\%) \\
& Mid  & 39 & 0.18 [-0.11, 0.75] & 25/39 (64.1\%) \\
& High & 39 & 0.41 [-0.09, 0.73]  & 23/39 (59.0\%) \\

\addlinespace[3pt]
Area-preserving
& Low  & 39 & 0.28 [0.10, 0.52] & 34/39 (87.2\%) \\
& Mid  & 39 & 0.30 [0.13, 0.65] & 35/39 (89.7\%) \\
& High & 39 & 0.37 [0.17, 1.04] & 36/39 (92.3\%) \\
\bottomrule
\end{tabular}
\end{table}

Table~\ref{tab:lb_frequency_generalization} shows a heterogeneous transfer of the stability improvement across spectral subspaces. The area-preserving family exhibits the most consistent improvement across frequency bands, whereas the conformal and Tutte families show stronger band dependence, with several bands improving in only approximately half of the valid configurations. These results show that transfer across the tested frequency bands depends on the baseline mapping family. They do not establish a reduction in amplification for every perturbation direction within a band.

\subsection{Factorization of differential-stability improvement}
\label{sec:operator_factorization_results}

The operator factorization established in Proposition~\ref{prop:operator_factorization} is evaluated before and after refinement to identify the mechanism underlying the reduction in differential sensitivity.

\begin{table}[t]
\footnotesize
\caption{Factorization of the differential-response change for the three representative cases. Ratios below one indicate a reduction after
parameterization refinement.}
\label{tab:operator_factorization}
\centering
\setlength{\tabcolsep}{5pt}
\renewcommand{\arraystretch}{1.08}

\begin{tabular}{lllcccc}
\toprule
Case &
Baseline &
Response &
$C^\star/C_0$ &
$\chi^\star/\chi_0$ &
$\beta^\star/\beta_0$ &
$\rho^\star/\rho_0$ \\
\midrule

Brain
& Conformal
& $H$
& 0.875 & 0.994 & 1.000 & 0.881 \\
&
& $K$
& 0.823 & 0.772 & 1.000 & 1.065 \\
&
& $\Delta_g r$
& 0.910 & 0.698 & 1.000 & 1.303 \\

\addlinespace[3pt]

Spot
& Area-preserving
& $H$
& 0.795 & 1.006 & 1.000 & 0.791 \\
&
& $K$
& 0.934 & 0.997 & 1.000 & 0.937 \\
&
& $\Delta_g r$
& 0.843 & 0.754 & 1.000 & 1.118 \\

\addlinespace[3pt]

Duck
& Tutte
& $H$
& 0.231 & 1.005 & 1.000 & 0.230 \\
&
& $K$
& 0.387 & 1.005 & 1.000 & 0.385 \\
&
& $\Delta_g r$
& 0.487 & 0.456 & 1.000 & 1.069 \\
\bottomrule
\end{tabular}
\end{table}

In Proposition~\ref{prop:operator_factorization}, $\chi$ is the operator norm of the discrete geometric Jacobian. The factor $\rho$ measures how closely the product $J_{G,L,S}E_{L,S}$ attains the bound $\|J_{G,L,S}\|_2\|E_{L,S}\|_2$, and thus describes the coupling between finite-band deformations and the geometric linearization. The factor $\beta$ measures the overall $H^2$-normalized scale of the finite-band evaluation operator. In the three cases in Table~\ref{tab:operator_factorization}, $\beta$ changes little, so the changes in $C_G$ are accounted for mainly by changes in $\chi_G$ and $\rho_G$.

The three representative cases illustrate distinct realizations of this mechanism. For Brain--conformal, the $H$ improvement is primarily coupling-driven, while the $K$ and $\Delta_g r$ improvements arise mainly from reduced estimator sensitivity. Thus, the same refined map acts differently on the response-specific linearizations. Spot--area-preserving exhibits coupling-driven reductions for $H$ and $K$, but a sensitivity-driven reduction for $\Delta_g r$. Duck--Tutte provides the clearest coupling-dominated example: the large reductions in $H$ and $K$ occur while the corresponding estimator sensitivities remain nearly unchanged, showing that refinement moves the accessible finite-band directions away from the dominant sensitive modes. Its $\Delta_g r$ response follows the complementary mechanism, with reduced estimator sensitivity partially offset by stronger coupling.

These response-dependent patterns follow from the shared parameterization update. Refinement changes the finite-band evaluation space seen by all three responses, but each response has a different geometric Jacobian and therefore a different set of sensitive directions. A single update can consequently reduce $\rho$ for one response while increasing it for another, or reduce $\chi$ while leaving the coupling nearly unchanged. Such compensation is consistent with the minimax objective: the optimization reduces the dominant response risk without requiring every factor of every response to decrease separately.

\begin{figure}[t]
\centering
\includegraphics[width=\textwidth]{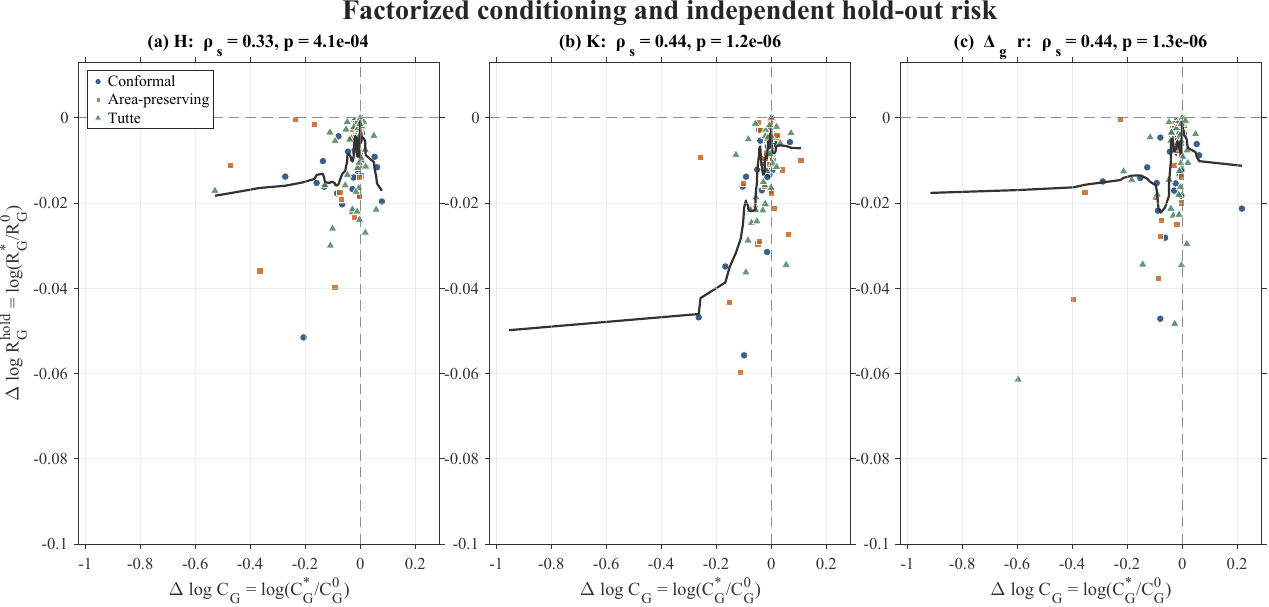}
\caption{\textbf{Association between changes in the factorized geometric term and independent hold-out risk.} Each point represents one surface--parameterization configuration. Negative coordinates indicate reductions after refinement. Marker shape and color identify the baseline parameterization family, the dotted lines denote no change, and the black curves show locally smoothed trends. Panel titles report the pooled Spearman rank correlations.}
\label{fig:cohort_factorization}
\end{figure}

The cohort-level relation between the factorized geometric term and the independent response risk defined in Section~\ref{sec:risk_functional} is shown in Figure~\ref{fig:cohort_factorization}, from which it can be observed that configurations with larger reductions in $C_G$ tend to have larger reductions in independent hold-out risk. The rank association is stronger for $K$ and $\Delta_g r$ than for $H$.

\subsection{Relation to conventional geometric distortion}
\label{sec:geometric_quality}

The relationship between differential-stability improvement and conventional parameterization quality is examined using relative improvements in angle and area distortion. Table~\ref{tab:differential_vs_conventional} reports within-family Spearman correlations between the independent hold-out improvements and the corresponding reductions in conventional distortion. After multiplicity correction, no significant association is detected for either area-distortion measure. Angle-distortion correlations are negative but not significant for conformal maps, whereas several are significantly positive for Tutte and area-preserving maps. Thus, conventional distortion changes do not provide a consistent surrogate for differential-stability improvement across mapping families.

\begin{table}[t]
\footnotesize
\caption{Association between independent hold-out differential-stability
improvement and reductions in conventional parameterization distortion.
Entries are within-family Spearman correlations $\rho$, with
Benjamini--Hochberg adjusted $q$-values in parentheses. Positive conventional
changes indicate reduced distortion.}
\label{tab:differential_vs_conventional}
\centering
\setlength{\tabcolsep}{3.8pt}
\renewcommand{\arraystretch}{1.08}

\begin{tabular}{llcccc}
\toprule
Mapping &
Response &
Angle mean &
Angle $P_{95}$ &
Area mean &
Area $P_{95}$ \\
\midrule

Conformal
& $H$            & -0.29 (0.232) & -0.18 (0.534) & -0.07 (0.953) & -0.07 (0.953) \\
& $K$            & -0.36 (0.207) & -0.30 (0.232) & +0.08 (0.953) & +0.03 (0.953) \\
& $\Delta_g r$   & -0.31 (0.232) & -0.21 (0.468) & -0.06 (0.953) & -0.04 (0.953) \\
& Combined       & -0.37 (0.207) & -0.25 (0.340) & +0.01 (0.953) & -0.01 (0.953) \\

\addlinespace[3pt]

Tutte
& $H$            & +0.34 (0.067) & +0.45 (0.017) & -0.10 (0.684) & +0.10 (0.684) \\
& $K$            & +0.39 (0.031) & +0.53 (0.010) & -0.05 (0.748) & +0.27 (0.174) \\
& $\Delta_g r$   & +0.40 (0.031) & +0.48 (0.010) & -0.06 (0.748) & +0.17 (0.464) \\
& Combined       & +0.39 (0.031) & +0.48 (0.010) & -0.09 (0.684) & +0.16 (0.464) \\

\addlinespace[3pt]

Area-preserving
& $H$            & +0.60 ($<0.001$) & +0.46 (0.006) & -0.09 (0.622) & +0.16 (0.500) \\
& $K$            & +0.68 ($<0.001$) & +0.51 (0.003) & -0.15 (0.500) & +0.08 (0.622) \\
& $\Delta_g r$   & +0.61 ($<0.001$) & +0.46 (0.006) & -0.09 (0.622) & +0.15 (0.500) \\
& Combined       & +0.62 ($<0.001$) & +0.48 (0.006) & -0.09 (0.622) & +0.15 (0.500) \\
\bottomrule
\end{tabular}
\end{table}

\begin{table}[t]
\footnotesize
\caption{Differential-stability improvement for the three representative cases. Here, we report the combined improvement on the training and independent hold-out probes. All values are percentages, with positive values indicating improvement. For a quality measure $D$, the reported relative improvement is $100(D_0-D_\star)/D_0$. Thus, positive values indicate reduced distortion or error, whereas negative values indicate deterioration.}
\label{tab:three_examples_quality_differential}
\centering

\setlength{\tabcolsep}{7pt}
\begin{tabular}{llccc}
\toprule
Case & Baseline & $L^\ast$ & Training & Hold-out \\
\midrule
Brain & Conformal       & 21 & +3.89  & +4.57 \\
Spot  & Area-preserving & 31 & +3.80  & +3.53 \\
Duck  & Tutte           & 9  & +11.91 & +11.41 \\
\bottomrule
\end{tabular}
\end{table}

\begin{table}[t]
\footnotesize
\caption{Conventional geometric-quality improvement for the three representative cases. Here, we report relative improvements in conventional parameterization and reconstruction quality measures. All values are percentages, with positive values indicating improvement. For a quality measure $D$, the reported relative improvement is $100(D_0-D_\star)/D_0$. Thus, positive values indicate reduced distortion or error, whereas negative values indicate deterioration.}
\label{tab:three_examples_quality_conventional}
\centering

\setlength{\tabcolsep}{2.7pt}
\begin{tabular}{lccccccc}
\toprule
&
\multicolumn{4}{c}{Parameterization distortion} &
\multicolumn{3}{c}{Reconstruction quality} \\
\cmidrule(lr){2-5}
\cmidrule(lr){6-8}
Case &
\shortstack{Angle\\mean} &
\shortstack{Angle\\$P_{95}$} &
\shortstack{Area\\mean} &
\shortstack{Area\\$P_{95}$} &
\shortstack{Recon.\\RMS} &
\shortstack{Recon.\\$P_{95}$} &
\shortstack{Normal\\error} \\
\midrule
Brain
& -0.46 & -0.59 & +0.08 & -0.10 & -0.06 & -0.14 & -0.06 \\

Spot
& +0.11 & +0.13 & -4.48 & -1.81 & +0.57 & +0.16 & +0.65 \\

Duck
& +0.04 & +0.06 &  0.00 & +0.04 & +0.14 & +0.17 & -0.11 \\
\bottomrule
\end{tabular}
\end{table}

As shown in Table~\ref{tab:three_examples_quality_differential} and Table~\ref{tab:three_examples_quality_conventional}, differential-stability improvement does not require a corresponding improvement in conventional parameterization quality. For Brain--conformal, the hold-out differential improvement is $4.57\%$, while both reported angle-distortion measures slightly deteriorate. For Spot--area-preserving, the hold-out improvement is $3.53\%$ even though the mean and $95$th-percentile area-distortion measures deteriorate by $4.48\%$ and $1.81\%$, respectively. Duck--tutte shows the largest hold-out improvement, $11.41\%$, while the conventional distortion measures change only slightly. These cases are consistent with the local non-reducibility result: scalar distortion measures do not encode all directional information relevant to the differential response.

\section{Discussion}
\label{sec:discussion}

\subsection{Interpretation of the results}
\label{sec:discussion_interpretation}
Finite spectral truncation makes parameterization part of the numerical representation. Proposition~\ref{prop:non_equivariance} shows that finite spherical-harmonic projection is rotation equivariant but not generally reparameterization equivariant, while Proposition~\ref{prop:non_reducibility} shows that scalar distortion does not determine all directional information entering a second-order response. Map distortion, reconstruction fidelity, and differential conditioning should therefore be regarded as complementary properties.

The numerical results support this distinction within the evaluated setting. Positive combined improvement persists on independent hold-out probes in 114 of 117 configurations. The factorization analysis further shows that refinement can act through changes in estimator sensitivity, directional coupling, or both. Transfer to principal curvatures and frequency-restricted perturbations is positive in many cases but depends on the baseline map and perturbation subspace; the refinement should therefore not be interpreted as uniform damping of all spectral directions.

\subsection{Limitations}
\label{sec:discussion_limitations}
The scope of these conclusions is limited by the perturbation model, discretization, and finite probe banks. Theorem~\ref{thm:probe_certification} controls worst-case amplification only on a prescribed deformation subspace, with explicit dependence on probe-frame conditioning and coverage, rather than certifying the full operator supremum over arbitrary normal perturbations. The experiments also use specific discrete geometric estimators and three spherical mapping families on genus-zero closed surfaces. Application-level consequences remain to be established: although curvature and related geometric features are used in registration, morphometry, and classification~\cite{QuekYargerKirbas2003,MofradEtAl2014,WangEtAl2023SPHARMOT,choi2025biophysical}, the present experiments do not determine whether improved conditioning leads to better discrimination, statistical power, or registration robustness.

\subsection{Extensions}
\label{sec:discussion_extensions}
The representation--operator viewpoint also suggests extensions beyond the present spherical-harmonic setting. Other compact reference geometries, structured perturbation models, and objectives combining differential conditioning with conformality, area control, or landmark constraints could be treated within the same framework. More generally, the parameterization, finite spectral space, and downstream operator may be designed jointly for the stability of the computation performed on the resulting representation.

\section{Conclusion}
\label{sec:conclusion}

We introduced a differential-risk criterion for spectral-degree selection and fixed-degree refinement of spherical parameterizations. The transfer formulation and stability analysis separate the contributions of sampling, spectral differentiation, estimator sensitivity, and directional coupling. The local non-reducibility result explains why scalar angle and area distortion do not capture all relevant second-order information. 

Fidelity-constrained degree selection followed by fixed-degree tangential refinement produces improvements that persist under independent perturbations across the tested mapping families, although transfer varies by response and frequency band. Altogether, our work suggests the importance of evaluating differential conditioning alongside reconstruction fidelity and map distortion when finite spectral surfaces are used for subsequent geometric analysis.

\bibliographystyle{ieeetr}

\bibliography{reference.bib}

\end{document}